\documentclass[acmsmall,screen,nonacm]{acmart}
\AtBeginDocument{%
  }

\setcopyright{acmlicensed}
\copyrightyear{2018}
\acmYear{2018}
\acmDOI{XXXXXXX.XXXXXXX}

\acmJournal{JACM}
\acmVolume{37}
\acmNumber{4}
\acmArticle{111}
\acmMonth{8}

\usepackage{xspace}

\usepackage{colortbl}
\usepackage{listings}
\lstdefinelanguage{Kotlin}{
  sensitive=true,
  morekeywords={fun,suspend,crossinline},
  morekeywords=[2]{Any,Unit,Continuation},
  morecomment=[l]{//},
  morecomment=[s]{/*}{*/},
  morestring=[b]"
}
\lstdefinestyle{kotlin}{
  language=Kotlin,
  basicstyle=\ttfamily,
  keywordstyle=\color{blue!60!black}\bfseries,
  keywordstyle=[2]\color{violet!70!black},
  commentstyle=\color{gray},
  stringstyle=\color{green!40!black},
  columns=fullflexible,
  keepspaces=true,
  showstringspaces=false
}

\ExplSyntaxOn
\newcommand{\httpheat}[3]{%
  \exp_args:Nx \cellcolor {red!\fp_eval:n {100 * (#3 - #1) / (#2 - #1)}}#3%
}
\ExplSyntaxOff

\usepackage{todonotes}

\newcommand\andreas[1]{\todo[author=Andreas, size=\small, color=orange!20, inline]{#1}}

\newcommand\zalim[1]{\todo[author=Zalim, size=\small, color=lime!20, inline]{#1}}

\newcommand{\Rplus}{\protect\hspace{-.05em}\protect\raisebox{-.05ex}{\texttt{+}}}
\newcommand{\cpp}{\text{C}\Rplus\Rplus\xspace}

\ifdefined\NOCOMMENTS
  \renewcommand{\todo}[2][1]{}
\fi

\newcommand{\FiberC}{\texttt{Fiber C}\xspace}

\usepackage[inline]{enumitem}

\newcommand{\bm}{\texttt}

\begin{document}

\title{Evaluating Stack Switching in WebAssembly}

\author{Ezra Cooper}
\email{ezra.cooper@ed.ac.uk}
\affiliation{%
  \institution{The University of Edinburgh}
  \country{UK}
}

\author{Amy Yin}
\email{yin.amy@ed.ac.uk}
\affiliation{%
  \institution{The University of Edinburgh}
  \country{UK}
}

\author{Frank Emrich}
\email{frank.emrich@ed.ac.uk}
\affiliation{
  \institution{The University of Edinburgh}
  \country{UK}
}

\author{Daniel Hillerstr{\"{o}}m}
\email{daniel.hillerstrom@ed.ac.uk}
\affiliation{%
  \institution{The University of Edinburgh}
  \country{UK}
}

\author{Andreas Rossberg}
\email{rossberg@mpi-sws.org}
\affiliation{%
  \institution{Independent}
  \country{Germany}
}

\author{Carlos Amedee}
\email{amedee@google.com}
\affiliation{
  \institution{Google}
  \country{US}
}

\author{Zalim Bashorov}
\email{zalim.bashorov@jetbrains.com}
\affiliation{
  \institution{JetBrains}
  \country{Netherlands}
}

\author{Francis McCabe}
\email{fgm@google.com}
\affiliation{
  \institution{Google}
  \country{US}
}

\author{Thibaud Michaud}
\email{thibaudm@google.com}
\affiliation{
  \institution{Google}
  \country{France}
}

\author{Cherry Mui}
\email{cherryyz@google.com}
\affiliation{
  \institution{Google}
  \country{US}
}

\author{Aleksandr Shefer}
\email{aleksandr.shefer@jetbrains.com}
\affiliation{
  \institution{JetBrains}
  \country{Netherlands}
}

\author{Veronika Sirotkina}
\email{veronika.sirotkina@jetbrains.com}
\affiliation{
  \institution{JetBrains}
  \country{Netherlands}
}

\author{Ben L. Titzer}
\email{btitzer@andrew.cmu.edu}
\affiliation{
  \institution{CMU}
  \country{US}
}

\author{Ricky Vetter}
\email{rvetter@janestreet.com}
\affiliation{
  \institution{Jane Street}
  \country{US}
}

\author{Jérôme Vouillon}
\email{jerome@tarides.com}
\affiliation{
  \institution{Tarides}
  \country{France}
}

\author{Conrad Watt}
\email{conrad.watt@ntu.edu.sg}
\affiliation{
  \institution{Nanyang Technological University}
  \country{Singapore}
}

\author{Sam Lindley}
\email{sam.lindley@ed.ac.uk}
\affiliation{%
  \institution{The University of Edinburgh}
  \country{UK}
}

\renewcommand{\shortauthors}{Cooper et al.}

\begin{abstract}
Compiling control-flow abstractions like light-weight threads, async/await, and generators to
WebAssembly typically requires whole-program transformations that
complicate compilation and impose runtime and code-size costs.
WasmFX extends WebAssembly with native stack switching based on effect
handlers, providing a common foundation for these features.
We evaluate WasmFX backends for C, Go, Kotlin, and OCaml and
implementation trade-offs in the V8, Wasmtime, and Wizard engines.
We compare performance against existing compilation strategies when using
these engines.
On artificial microbenchmarks involving tight context-switching loops,
existing techniques sometimes outperform WasmFX.
However, as the stack becomes deeper, WasmFX gains a substantial
advantage over Asyncify, the transformation used by our C baseline to
emulate stack switching.
Even with substantial scope for further optimisation, current WasmFX
implementations deliver competitive performance on macrobenchmarks
without requiring whole-program transformations.
\end{abstract}

\maketitle

\section{Introduction}
\label{sec:intro}

WebAssembly (Wasm)~\citep{HaasRSTHGWZB17} is a portable,
general-purpose bytecode with more than two dozen different
implementations, including all major Web browsers. It can be compiled
from a multitude of languages, supports safe and efficient code
execution within sandboxed environments like webpages, and has proven
itself as an effective substrate for running and compartmentalising code from
untrusted sources.
However, Wasm 3.0~\citep{Wasm3.0-spec}, the current Wasm standard, has
no native support for non-local control flow features beyond exception
handling. Existing techniques for compiling source language features
like concurrency are therefore forced to perform whole-program
transformations, for example transformations that make the stack
explicit, add extra function parameters, or add more local control-flow machinery within relevant
functions.

\emph{WasmFX} or \emph{stack switching} is a proposed extension to
Wasm that aims to ameliorate the difficulty of compiling concurrency
and other advanced control-flow constructs by adding specialised
instructions for suspending and resuming execution stacks.
An initial design including the static and dynamic semantics of WasmFX
is given by \citet{PhippsCostinRGLHSPL23}.

At the time of writing, the WasmFX proposal is at stage three (out of
five) in the Wasm standardisation process~\citep{WasmFX-explainer},
enjoying full implementations in the Wasm reference interpreter and
the Wasmtime~\citep{Wasmtime-eng-docs}, Wizard~\citep{Wizard-eng}, and
V8~\citep{V8-eng} engines. Implementation work in the SpiderMonkey
engine~\citep{SpiderMonkey-eng} is underway, and the proposal is now
fully supported by the Binaryen toolchain~\citep{Binaryen-repo}.
WasmFX also has a Rocq specification built on
WasmCert-Rocq~\citep{WattRPBG21}, an associated program logic
Iris-WasmFX~\citep{LegoupilPBLP26}, and a specification in Wasm
SpecTec~\citep{YounSLRBGLPRWR24} using bubbling
semantics~\cite{FelleisenFKD86,KameyamaKS11}.

This paper examines the practicalities of implementing WasmFX in
existing \emph{engines} and \emph{producers} that compile
source-language control-flow features to WasmFX. We describe engine
implementation trade-offs and evaluate the proposed design across
producers against existing compilation strategies
(``baselines''). Broadly, we find that baselines can outperform WasmFX
on tight, context-switch-intensive microbenchmarks, while WasmFX can
be competitive with or outperform baselines on realistic applications
and consistently produces binaries 15--40\% smaller. We identify stack
depth as an important performance factor: moderate and deeper stacks
perform better on WasmFX than on baselines. We also characterise the
difficulty of targeting WasmFX from existing producers, particularly
how well it fits onto existing compiler structures. Finally, we
explore alternative variations such as symmetric
switching~\citep{WasmFX-explainer}.

\paragraph{Contributions}
Our main contributions are as follows.
\begin{itemize}
  \item WasmFX extensions implemented in the V8, Wasmtime, and Wizard
    engines~(Sec.~\ref{sec:engines}).
  \item Producer backends targeting WasmFX for C, Go, Kotlin, and
    OCaml~(Sec.~\ref{sec:producers}).
  \item An evaluation of the engines and producers against a
    collection of microbenchmarks stressing the key bottlenecks of
    WasmFX and a collection of macrobenchmarks programs capturing more
    realistic use-cases~(Sec.~\ref{sec:experiments}).

\end{itemize}
Sec.~\ref{sec:design} outlines the design of WasmFX.
Sec.~\ref{sec:related} discuss related work and
Sec.~\ref{sec:conclusion} concludes.

\paragraph{AI Use.}
ChatGPT Sol and Astra models were used to assist in porting the
memcached benchmark to Wasm and in a throw-away experiment to explore
future potential for optimising V8.

\section{Design of WasmFX}
\label{sec:design}

WasmFX~\cite{PhippsCostinRGLHSPL23} is designed to allow the
implementation of a wide variety of control operations that appear in
source languages, while being
\begin{enumerate*}
  \item type-safe,
  \item precisely specified (via operational semantics),
  \item practical to implement (for engines) and to target (by compilers), and
  \item sufficiently efficient (in space and time) in practice.
\end{enumerate*}
The design is based on \emph{effect handlers}~\cite{PlotkinP13}, which
provide a structured and type-safe form of \emph{delimited
continuations} and whose expressiveness is
well-established~\citep{KammarLO13,BauerP15,ForsterKLP19}.
Multicore OCaml~\citep{Sivaramakrishnan21} (now OCaml 5) pioneered
high-performance implementation of effect handlers and inspired the
design of WasmFX.

\subsection{Overview}
\label{sec:designw}

\begin{figure}
\includegraphics[width=20em]{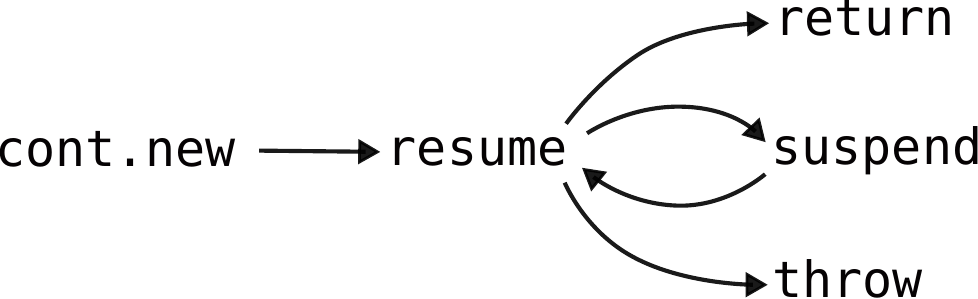}
\caption{The life cycle of continuations.
  \label{fig:cont-workflow}}
\end{figure}

WasmFX is centred around three core instructions:
\begin{itemize}
\item \verb|(cont.new| \verb|$funcref)|, creates a fresh continuation from a function reference;
\item \verb|(resume| \verb|(on $tag $label)|* \verb|$contref)|, passes control to a continuation;
\item \verb|(suspend| \verb|$tag)|, passes control back to a resumption point identified by a tag.
\end{itemize}
Fig.~\ref{fig:cont-workflow} shows the general work-flow of using continuations via these instructions.
In implementation terms,
a (first-class) continuation is the type-safe view of a (non-active) execution \emph{stack},
with the instructions
allocating a new stack (\verb|cont.new|),
switching to a child stack (\verb|resume|),
or switching to an ancestor stack (\verb|suspend|).
We hence often use the terms ``continuation'' and ``stack'' interchangeably,
although the relation isn't necessarily 1:1 (see below).

Two auxiliary instructions bear mentioning: \verb|cont.bind| creates a
new continuation with some of its parameters bound to given data,
allowing continuations to be flexibly adapted to different needs
within a program. And \verb|resume_throw| allows injecting an
exception into an existing continuation, usually for the purpose of
terminating it. A variant thereof, \verb|resume_throw_ref|, does the
same but with an exception reference.

The parent/child relationship between stacks is dynamic and established temporarily by resuming a non-active stack.
Child stacks can themselves resume execution on other stacks,
giving rise to a transitive ancestor relation.
Execution can suspend to any ancestor, by way of a runtime \emph{tag}.
To that end, every resumption installs a \emph{handler} for a set of tags
and suspension transfers control to the most recent handler for the given tag
(more precisely, the jump label it declares for that tag),
analogous to how exception handlers are selected when throwing an exception.

\begin{figure}
  \includegraphics[width=\textwidth]{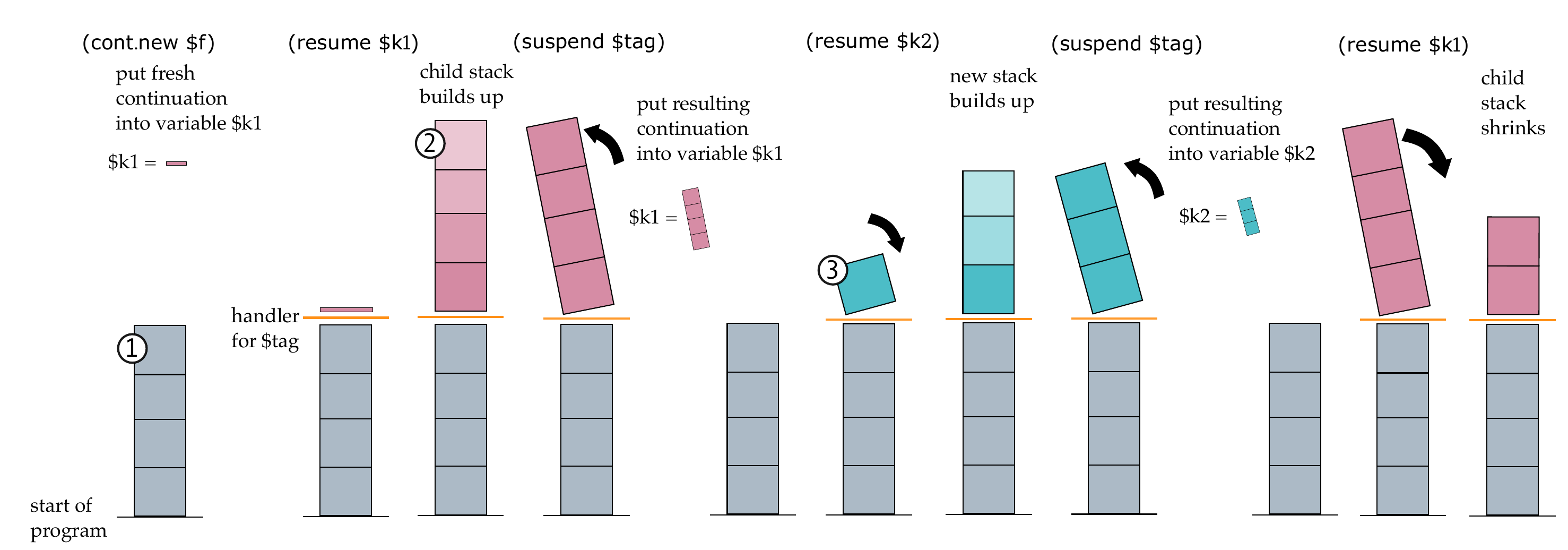}
\caption{The life-cycle of WasmFX stacks, through resume and suspend.
  \label{fig:stack-switching}}
\end{figure}

Call stacks are merely an implementation technique and their internals
cannot be manipulated directly in WasmFX.
Nonetheless, picturing them can aid understanding of how continuations
work in WasmFX. Conceptually, a call stack consists of a \emph{frame}
for each currently-active function, that e.g. holds arguments, local
variables, and other local state.
Execution starts on the ``main'' stack,
pictured in Fig.~\ref{fig:stack-switching} in grey,
where each box symbolises a single call frame.

The instruction \verb|cont.new| takes a function reference and allocates a new stack that is initially inactive and empty except for a stub frame representing the call to that function.
In Fig.~\ref{fig:stack-switching} this is depicted as the red stack, marked (2).

When the program invokes that continuation using \verb|resume|,
this stack is conceptually attached to the top of the current stack.
Further function calls will hence push call frames to the new stack.
At the boundary between the two stacks the instruction installs the declared handler.
When execution \emph{returns} from a child stack regularly without suspending,
then the continuation has terminated and the underlying stack can be freed up again or recycled.
Execution then continues past the \verb|resume| instruction.
Similarly, an exception thrown on a child stack propagates to the parent.

If, however, execution on the child stack suspends back to the
handler---by executing \verb|suspend| with a tag that matches the
handler's---then the stack is detached again,
control passes to the jump label declared in the handler,
which receives a reference to the new continuation on the operand stack.
The handler installed by \verb|resume| hence acts as a \emph{delimiter} for the dynamic scope of the continuation captured at the suspension point.
Because it is possible to suspend to a lower ancestor stack,
this continuation may logically stretch multiple stacks,
whose inner connections remain intact.
Resuming such a continuation will reattach the entire tower of stacks.

The handling code can store the received continuation in a variable or data structure for later use.
In a scheduler-like use case,
it could then select a different continuation (green in the picture) to resume afterwards,
before eventually invoking the one just captured again.

In addition to passing control back and forth,
\verb|resume| and \verb|suspend| can also pass arguments along in both directions.
The number and types of these arguments are also coordinated by the chosen tag,
which is declared in a Wasm module with a fixed static type,
allowing for type-safe transfer of arbitrary values without the need for interference-risky side-channels like global state.

As an optimisation, the current design of stack switching also
includes a \verb|(switch $tag $contref)| instruction, which suspends
execution up to the handler for \verb|$tag| and then immediately
resumes the provided continuation, effectively merging consecutive
invocations of \verb|suspend| and \verb|resume|. This can be used to
implement a ``direct switching'' discipline, providing a modest
performance increase in the case that there is no need to execute user
code in the parent handler~(Sec.~\ref{sec:switch}).

The static type of a continuation records the types of arguments to be
passed back, as well as the return type of the overall continuation.
It hence represents a \emph{typed view} of a stack.  In particular,
execution can suspend from the same stack using different tags at
different points in time, hence yielding continuations of different
type. To ensure type-safety while reusing the same stack,
continuations are \emph{single-shot}, i.e., every \verb|suspend|
generates a new continuation of appropriate type, and every
continuation can only be used once.  The attempt to reuse a
continuation, even when the underlying stack is still alive, results
in a trap.  In Sec.~\ref{sec:engines} we discuss an efficient way to
detect reuse using \emph{generational pointers}.
For more details about the design and semantics of WasmFX, we refer
the interested reader to the article of \citet{PhippsCostinRGLHSPL23}.

\subsection{Design discussion}
\label{sec:design-discussion}

The \verb|resume| instruction both invokes a continuation and installs
a handler.  With traditional effect handlers these actions are
provided by two separate primitives.  This fusion is motivated by
efficient implementation: it creates a 1:1 correspondence between
handlers and active stacks, i.e., there is exactly one handler at
``the bottom'' of every link between active stacks, and only there.
The \verb|suspend| instruction hence need not walk stacks to find a
handler, but need only look at each linked stack---in practice,
there is often only a single linked stack.  Moreover, \verb|suspend|
does not need to allocate or copy a stack segment to capture the
continuation up to the handler; instead the stack (or chain of stacks)
can simply be unlinked as a whole.

Any need for moving or copying stack frames to capture a continuation
would have unfortunate consequences.  For example, Wasm engines
sometimes call into runtime functions implemented in C, or Wasm
programs make host calls to C, which implies that C stack frames might
appear on the stack.  Due to C's ability to produce pointers into the
stack, such stack frames are highly immobile.

Suspend and resume can be thought of as a form of \emph{delimited
continuations}~\cite{DanvyF90} or as a form of
\emph{effect handlers}~\cite{PlotkinP13}. Delimited continuations are
much like suspend/resume, but traditionally they do not support
multiple independent tags delimiting different extents of the stack.
Effect handlers are more commonly found in high-level languages.
Handlers in languages like
OCaml~5~\citep{Sivaramakrishnan21}
define a dynamic scope through their syntactic form, and each handler
provides a handling case for one or more effects (the various effects
corresponding to our tags in WasmFX). These effects typically
represent high-level program operations that might interact with the
outside world or might represent rich control-flow features in
patterns like cooperative concurrency, generators, and so on.

Independent tags are valuable for composing multiple separate
control-flow features independently.  Consider, for example, a use
case where a producer wants to implement both light-weight threading
and generators.  A natural implementation is to have an outer handler
for scheduling thread fibers, and inner ones for each generator loop.
A fiber will need to be able to yield from inside a generator,
bypassing the generator's driver loop and suspend to the thread
scheduler instead.  In WasmFX, this is seamless, since such a suspend
operation will simply suspend the inner handlers as well, and the next
resumption will automatically reinstate them without further
bureaucracy or cost. The scheduler is not even aware of their
existence.

Moreover, tags are essential for connecting static type information
between suspend and resume sites. Without tags, only homogeneously
typed (or no) arguments could be passed along with any control
transfer, which complicates patterns with multi-sorted suspension.
The result type of continuations would also need to be fixed globally,
unless a typed reference to the targeted handler is required to be
explicitly threaded to every suspend site instead, which again would
induce a whole-program transformation and does not compose well when
multiple handlers are used.

The outer boundary of the Wasm call chain, where the host calls into a
Wasm function, can be naturally thought of as a handler as well.
If the host environment has no facility to handle suspension, as is
the case in a JavaScript embedding of Wasm, for instance, then this
outer handler turns any unhandled effects into a runtime error,
preventing inadvertent capture.
While undelimited continuations as provided by variants of
\verb|callcc| would be unsafe for this reason (or at least, would
require onerous safety checks), as discussed in Sec.~\ref{sec:designw}
the \verb|switch| instruction can be used to support direct switching
\textit{with respect to a handler} determined by \verb|$tag|.

\section{Engines}
\label{sec:engines}

Some common implementation considerations are: (1)~representation of
one-shot continuations, (2)~libcalls vs inlining, and (3)~stack
management.

\paragraph{Continuation representation.}
As Wasm continuations are one-shot, engines must detect a
re-invocation of a continuation object and trap in an orderly
fashion.
Engines adopt two main implementation strategies. One is
\emph{poisoning}, where a used continuation object is marked as
unusable and suspending requires allocating a fresh continuation.
The other, \emph{generational pointers}, extends each continuation
pointer and each continuation object with a generation
count~\cite{Valois94,MichaelS96}. When creating a new, valid pointer
to a continuation, the generation count from the continuation object
is included with the pointer (it is a \emph{fat pointer}). When a
continuation is invoked, the engine checks that the generation count
in the fat pointer matches the generation count in the continuation
object---if so, the invocation is valid and can proceed, otherwise it
traps. Once we perform that valid invocation, the generation count in
the \emph{object} is incremented, effectively invalidating all the
pointers to that object.
Generation-counting allows reusing previously-allocated continuation
memory, as the counter invalidates all previous pointers to the
object, while new pointers can be created by copying the new
generation count.
Concretely, this means that only \verb|cont.new| allocates a fresh
continuation object, whereas \verb|suspend| simply mutates the pointer
and updates the counter of the continuation object associated with the
current continuation.

\paragraph{Libcalls vs inlining.}

The engines generally have the ability to translate Wasm code to
machine code, which gives good performance. But some instructions may
not admit straightforward code generation, so a call to engine library
code is needed, and this typically involves shifting calling
conventions to those of the engine's implementation language, as well
as disrupting tight optimisations that applied to the generated code.
Thus, engines which use libcalls for certain WasmFX instructions may
see a penalty.

\paragraph{Stack management.}
Stack switching requires engines to allocate and manage multiple
execution stacks. Allocating stack memory, including any guard pages,
can require costly system calls; pooling completed stacks for reuse
amortises this cost, at the expense of retaining unused memory. Stack
size presents a further trade-off: large fixed-size stacks can impose
substantial memory costs when many continuations coexist, while small
stacks limit recursion and call depth. Growable stacks allow a smaller
initial allocation that expands on demand, for example by linking
additional stack segments as needed. This reduces the need to
provision each stack for its maximum anticipated depth, but introduces
implementation complexity and overhead when stacks grow. Making system
calls may also require switching back to the main stack, since the
runtime or library code involved may assume more stack space than a
small continuation stack provides.

\subsection{Wasmtime}
\label{sec:wasmtime}

Wasmtime is a production standalone engine developed by the Bytecode
Alliance commonly used in serverless and edge computing.
Though it supports the Wasm garbage collection instructions, it does
not implement an efficient garbage collector, and continuations are
not collected at all.
As such, we primarily use it for testing C, and not the
other languages, which rely on garbage-collection.
The current implementation supports only fixed-sized stacks, but in
future we plan to experiment with growable stacks in Wasmtime.

\paragraph{Continuation representation.}
Continuation objects in Wasmtime are implemented using generational
pointers.
The underlying continuation that a continuation object points to is
then represented as contiguous executable memory along with
metadata. The active spine of the induced continuation tree is
represented as a singly-linked list of
continuations~\cite{BruggemanWD96}, meaning each continuation metadata
object contains a pointer to its parent stack. An inactive spine, i.e.
a linked list of suspended continuations, is a circular linked list,
where the handler of the suspension (tail of the list) points directly
to the suspendee (head of the list). This representation enables
\verb|resume| to be realised as a constant time operation, as the tail
of the list can readily be attached to the prefix of the current
continuation, whilst the resumption point can readily be fetched.

\paragraph{Managing continuations}
Every instruction, save for \verb|cont.new|, is inlined in generated
native code. This means that a stack switch simply saves the
live registers and then rewrites the stack
pointer~\cite{EmrichH25}. The generated code is generic whether it was
resumed by \verb|resume| or \verb|resume_throw|. This entails that
\verb|suspend| emits a post-resume epilogue, checking whether an
exception value was returned or whether a collection of values were
returned.
The \verb|cont.new| instruction interacts with the engine to acquire a
new continuation object. In Wasmtime this interaction is implemented
through a library call to the engine. Execution leaves Wasm via a
Wasm-to-engine trampoline. On the other side of the trampoline the
engine can execute arbitrary code, interacting with the underlying
operating system to source the backing memory for the continuation
object. Execution re-enters Wasm via an engine-to-Wasm trampoline.
Our implementation provides a stack-pooling option, which
substantially improves the performance of benchmarks that allocate
many continuations.

\subsection{V8}
\label{sec:v8}

The V8 engine is the most complicated and widely-deployed one we have
studied, and its deployment places a number of constraints on the
implementation. It has many architecture targets and makes an
attractive target for attackers, thus security hardening is especially
important.

\paragraph{Engine constraints}
V8 is a combined engine that supports both JavaScript and WebAssembly,
maintains backends for many architectures beyond x86 and ARM
(including PPC, IBM s390, LoongArch64, RISC-V, and MIPS64), and is
embedded into a host environment (Chrome, Node, etc.). It is also the
result of hundreds of person-years of optimisation work, where design
choices that were valid in the absence of stack switching become
obstacles to stack switching.
Prior to stack switching, all V8 execution inhabited the host's
\emph{system stack}, which the host's own code also used. Parts of the
engine and the host environment can walk the stack dynamically during
execution---for example, when running sampling profilers. Supporting
continuations requires updating stack walkers and profilers to
recognise the non-linear \emph{resume chain} of active continuations.
To prevent memory-safety vulnerabilities from becoming exploitable, V8
relies among other things on a heap sandbox and stack guard pages.
Because \cpp runtime code and JavaScript assume execution on the
host's system stack, V8 must switch from the active Wasm continuation
stack back to the central stack whenever the code invokes a JavaScript
function, a host API, a non-wasm builtin or an internal runtime
function (such as a slow-path heap allocation). Tracking all these
places and implementing the switch for each different kind of
transition was significant work.

\paragraph{Architecture and representation}
The V8 implementation uses poisoning without generational pointers,
meaning that it must allocate a new continuation on every suspend.
In future it may be worth investigating a generational pointer
implementation, but doing so would be a substantial undertaking given
that V8 currently has no support for any form of such ``fat
pointers''.
The penalty of allocating a new continuation object on a suspend is
somewhat mitigated by V8's high-performance garbage collector.
Allocating memory and creating guard pages requires two separate
system calls.
For comparison, this has been measured to cost about 300
resume/suspend cycles.
To amortise this cost, finished stacks are moved into a stack pool,
and \verb|cont.new| recycles them. When a previously finished stack is
available, \verb|cont.new| is approximately 100x faster.
By default V8 provides fixed size stacks.
However, a growable stack implementation based on segmented
stacks~\cite{Alvarez-Picallo24} is also provided.
For garbage collection, V8 maintains a global list of live stacks and
scans them synchronously during the GC's pause. The stacks are not
owned by their heap object: the stack must explicitly finish (by
returning or throwing an exception) to release the memory.

\subsection{Wizard}

Wizard is an academic engine primarily aimed at research.
As a more teaching-, study-, and instrumentation-oriented virtual
machine, it has a smaller codebase (about 29,000 SLOC) than other
engines and fewer optimisations.
Wizard has three execution tiers: \texttt{v3-int}, a portable,
canonical, reference-interpreter design written in the host language
(Virgil)~\citep{Titzer06}, \texttt{fast-int}, a fast interpreter
written in hand-written assembly via a macro assembler, and
\texttt{spc}, the single-pass baseline compiler for the x86-64
architecture. Stack switching is implemented in all three execution
tiers. Modifications shared across the tiers include the binary
parser, instruction description/enumeration, code validator, and
runtime representation of instances. Functions are decorated with
additional metadata for finding resume/switch handlers and include
additional sidetable entries for in-place interpretation.

\paragraph{Native stacks for native tiers}
To be competitive with state-of-the-art virtual machines for Wasm, the
fast execution tiers of Wizard use the native stack pointer on x86-64.
To support this, host-to-Wasm and Wasm-to-host function calls in
Wizard go through assembly stubs that switch the native stack pointer.
Again, some difficulties arise with exception handling. Similar to
\texttt{v3-int}, the native tiers of Wizard had already been
generalised to allow exception handling to unwind Wasm execution
frames. And in the presence of host-to-Wasm calls, exception handling
exposes Wasm exceptions to host callers, and stack walks must stop at
host-to-Wasm call boundaries. Similarly, stack switching introduces
the possibility that Wasm code can suspend at a point where there are
host frames above the current location. But the host-to-Wasm interface
effectively introduces a handler for all tags, so that a suspend does
not actually capture anything across the host boundary.
Thus Wizard can simply run all Wasm code on dedicated native stack
segments rather than reusing the host language stack; host-to-Wasm
calls run on a fresh stack segment, which, if it suspends, becomes a
continuation to which the calling code has a robust reference. That
neatly works around the host language's runtime; it never needs to
search the heap for host language frames, since they can only ever be
part of an active stack, not a suspended one.

\paragraph{Generational pointers and inlining}
For continuation representation, Wizard implements a generational
pointer design, which requires no heap allocation for normal
resume/suspend cycles. Additionally, since well-behaved programs
eventually return from stacks,
the stack resource can be recycled back into a per-thread stack pool
for reuse. Creating a new continuation with \texttt{cont.new} simply
takes a stack resource from the head of the list, if there is one.  In
the fast interpreter, Wizard implements continuation instructions by
calling to the runtime, which has significant overhead. In contrast,
its single-pass baseline compiler inlines all of the work of the
runtime calls into the calling function for all of the stack switching
instructions except \texttt{cont.bind}, which ranges from 20 to 80
machine instructions. For suspend, this includes inlining a search,
since it must walk ancestor stack chains and consult metadata which is
indexed by resumption site location.

\section{Producers}
\label{sec:producers}

Each producer has a baseline implementation without WasmFX and a new
WasmFX implementation. We first summarise the baseline techniques in
order to explain the challenges of achieving competitive performance
using WasmFX.

The Kotlin, Go, and C baselines use state-machine transformations: an
ID represents the position within a function, and a jump table
dispatches to that position~\citep{KrohnKK07}. Kotlin and OCaml use
continuation-passing style (CPS) transformations, which split source
functions into smaller functions and pass an explicit continuation
argument to some or all calls~\citep{DanvyF90}. (Kotlin uses both.)

Kotlin explicitly differentiates functions that \emph{can} suspend
from those that cannot, so those that cannot need not be transformed at
all. Go, on the other hand, has the feature that any function can
suspend due to the intervention of the runtime, so all functions have
the state-machine translation. The C baseline, Asyncify, will avoid
applying the transformation if its algorithm can prove that a function
will never suspend, but this analysis is fairly conservative.

State-machine schemes typically have a way to begin unwinding, that
is, returning outward frame-by-frame, usually begun by having a
sentinel return value that is checked after each function call; the
presence of the sentinel causes each frame to return until reaching
some outer stopping point. This is true of Asyncify, Go and Kotlin.
Two options are available for rewind, or re-entering an inner scope:
Some schemes (e.g. Asyncify) simulate the original calling pattern,
calling in one by one while following a shadow stack in linear memory.
Other schemes (Go) may call directly into the innermost frame of a
target stack, which means that when that frame returns, the outermost
frame must then call into that frame's original caller.

A CPS scheme, rather than using positional labels for places inside a
function, will break the source function into many, so that a
broken-out fragment becomes an entity that can be referenced and
passed. The captured continuations take the form of closures that
reference such a function fragment together with local data, and these
can chain to form full "stacks".

Each of the baseline producers has a way to store local data in the
heap or linear memory, since the Wasm stack itself cannot be
manipulated directly in base Wasm. Some schemes (notably Go) put all
local data in the linear memory. Asyncify uses the Wasm stack for the
fast (non-unwinding) case, but then spills all locals to the linear
memory, frame-by-frame, during unwinding. OCaml uses the Wasm heap
objects, a part of the Wasm 2.0 GC subsystem.

The suspend/resume implementations tend to be mutually similar, with
an outer scheduler using a \verb|resume| instruction to frame the
invocations of the various threads, and threads using
\verb|suspend| to jump out to the scheduler. Some specifics of each
producer are nonetheless detailed below, along with any quirks of the
source language relevant to the implementations.

\subsection{C}
\label{sec:fiber-c}

C has no built-in primitives for lightweight threading, so we
developed a small library, named \FiberC, which provides an interface
for direct-style cooperative concurrent programming based on a single
universal control effect~\cite{Filinski94}. This library enables us to
instantiate each source program using either WasmFX instructions
or the Asyncify API.
The library's operations are shown in
Fig.~\ref{fig:fiber-c-interface}.

\begin{figure}
  \begin{verbatim}
  fiber_t fiber_alloc(fiber_entry_point_t entry);
  void fiber_free(fiber_t fiber);
  void* fiber_yield(void *arg);
  void* fiber_resume(fiber_t fiber, void *arg, fiber_result_t *status);
  \end{verbatim}
\caption{Operations of the \FiberC interface. \label{fig:fiber-c-interface}}
\end{figure}
The \verb|fiber_alloc| and \verb|fiber_free| operations create and
destroy a fiber object. A new fiber is given a function pointer at
which to start work. The \verb|fiber_resume| switches control to a
given fiber, passing an argument and receiving both a user payload
(the \verb|void*| return value), and a status out-parameter which
indicates whether the fiber has exited, encountered an error, or is
still resumable.
The \verb|fiber_yield| suspends the current executing fiber, yielding
control and passing the payload \verb|arg| to its immediate enclosing
instance of \verb|fiber_resume|. The caller of \verb|fiber_resume|
must inspect the status value to determine the validity of the
returned payload.

\paragraph{Baseline: Asyncify}
\label{sec:asyncify}
The baseline implementation of \FiberC uses the Asyncify
transformation, a part of the Binaryen toolchain~\cite{Binaryen-repo}.
Asyncify transforms arbitrary Wasm code into an equivalent state
machine form, enabling the code to unwind and rewind the execution
stack at designated suspension points in the original source
program~\cite{asyncify} identified by uses of the Asyncify
API. For example, \verb|fiber_yield| uses that API's
\verb|asyncify_start_unwind| to begin the unwinding, which triggers
code within the Asyncify's state machine to spill the live local
variables to a heap-allocated structure, and return progressively
outward.
To reinstate a captured continuation, similar \emph{rewind} primitives are used.
The state machine restores the context by replaying the frames of the
stored stack, in each frame copying the live variables from the heap
structure back onto the Wasm stack.

\paragraph{Suspend/resume implementation}

The suspend/resume implementation of \FiberC implements
\verb|fiber_resume| with a WasmFX \verb|resume| instruction and
\verb|fiber_yield| to a WasmFX \verb|suspend| instruction using a
single tag, \verb|$Yield|.

As seen in Sec.~\ref{sec:experiments}, the overhead of
context-switching with the WasmFX backend can be constant irrespective
of stack depth and frame sizes, yet the costs can be relatively
large due to machine effects such as poisoning the branch predictor,
or invalidating the CPU's instruction cache~\cite{EmrichH25}.

\paragraph{C Linear Stack}
\label{sec:shadow-stacks}

C pointers to stack items cannot readily be mapped to a Wasm
primitive, because Wasm prohibits taking the address of an element on
the stack. Thus, clang implements such pointers by way of maintaining
parts of the C execution stack in the linear memory. This stack is
known as the C linear stack.

To maintain the validity of the linear stack it too must be swapped
when a Wasm stack switch occurs. In the Asyncify backend, we get this
administrative work for free, since it uses only a single Wasm
execution.
However, it prohibits passing stack-item pointers across
context switches, because the addresses of the pointees are not
stable, since they may have been moved temporarily to an Asyncify heap
structure. Programs using that feature become ill-behaved.

In the WasmFX backend, we maintain a C linear stack per continuation,
thus we switch the C linear stack and continuation stack in
tandem. The C linear stacks remain stable, meaning it is actually
possible to pass stack pointers across contexts with the WasmFX
backend. An alternative implementation of the C linear stack handling
would be to copy a prefix of it to a designated heap area on each
stack switch. In our experiments the difference in performance is
negligible, thus we opted for the simpler implementation.

\subsection{Go}
\label{sec:implementation-go}

We implemented a preliminary prototype WasmFX backend for Go (based on
Go 1.27).
Go supports a native concurrency mechanism called \emph{goroutines},
and a message-passing system through \emph{channels}. The prototype
calls suspend/resume from the goroutine switching runtime.

\paragraph{Baseline: State machine}
\label{sec:go-impl}

The baseline implementation uses an outermost stack frame, called
\verb|wasm_pc_f_loop|, which repeatedly invokes the ``current
function'' in a loop. Code that wishes to trigger a goroutine switch
will place the new target stack in a global variable and then return
frame-by-frame to the loop, which invokes the new stack's
current routine. Each transformed function has a jump table at its
top, which is also used for interior control-flow.

All function arguments and return addresses are passed in linear
memory, which supports the stack switching feature but also the
garbage collector---the latter needs visibility into all stacks, which
is not possible for true Wasm stacks.

\paragraph{Suspend/resume implementation}
The implementation of the WasmFX backend using suspend and resume
instructions was largely routine.
Crucially, the outermost frame that calls a function based on the
current stack's topmost PC value can be straightforwardly replaced
with a function that instead uses \verb|resume| to resume the current
goroutine's stored \emph{continuation}.

Some technical difficulties arose in the interaction of the stack
switching with a large existing runtime scheduler, which shed some
light on rough edges of the WasmFX design, but these were overcome.
Full details can be found in the appendix.

\paragraph{Discussion}

Various aspects of the baseline would ideally be removed in the WasmFX
approach, but we find that many of them are still needed for another
aspect of the Go system---for example the GC requirement of visibility
into stack data. The jump table should be eliminable under WasmFX, but
the compiler has made the transformation to a jump-table format early
in its pipeline, creating an engineering challenge to recreate natural
control flow. Early experiments with such a technique show promising
speed gains, but these are not ready for publication.

\subsection{OCaml}
\label{sec:implementation-ocaml}
OCaml provides \emph{effect handlers} as its primitive mechanism for
non-local control flow~\citep{Sivaramakrishnan21}, upon which
lightweight threads and other features are built. Performing an effect
in OCaml jumps to a dynamically-installed effect handler in the call
stack of the effect, capturing its OCaml continuation, and that
continuation can later be resumed to the point following the effect.
OCaml effects and handlers potentially offer a tight fit to WasmFX's
suspend and resume operations, but we will see that some impedance
mismatch remains.

A crucial difficulty comes from the fact that OCaml effect tags can be
created at runtime, while WasmFX tags are static. Thus, the WasmFX
backend uses just a single tag, \verb|$effect|. This effectively
neuters the ability of the Wasm engine to search up the stack for a
matching handler; every suspend call will suspend to the very nearest
handler. Consequently, the OCaml runtime performs explicit forwarding
of effect operations whenever the current handler does not handle the
said operation.

\paragraph{Baseline: CPS}
\label{sec:ocaml-cps}

The Wasm compiler has multiple backends. We use the CPS backend as
experimental baseline; the others are explained in the appendix.

The CPS implementation is a variation of the translation due to
\citet{HillerstromLAS17}. It selectively transforms every function
such that every function takes an extra argument, which is a closure
that it calls with a result, instead of returning.
Once the program is in CPS, the stack is explicit, as a series of
heap-allocated closures that in turn point to the next closure
outward. Performing an effect and resuming a continuation are $O(1)$
operations that manipulate the list with a few closure calls and
pointer updates.

The downside is that CPS slows down ordinary code. What would
otherwise be an ordinary non-tail call now requires a closure to be
allocated for the continuation. Our experiments
(Sec.~\ref{sec:experiments}) display this trade-off: switching is
cheap, but
code that rarely or never switches slows down.
An experiment using our computation-heavy \verb|pi| benchmark with all
the context-switching removed ran 42\% slower under the CPS
transformation than on a direct compilation.

The transformed code is also larger: on a large program, the
OCaml-to-JavaScript compiler, the CPS version is about 20\%
larger than the version compiled with effect handlers disabled
(5.37\,MB vs.\ 4.48\,MB).

\paragraph{Suspend/resume implementation}
\label{sec:ocaml-wasmfx}

The WasmFX implementation leaves the compilation of user code
untouched: the CPS transformation is skipped. User code is compiled as
if effect handlers did not exist, and the code size is the same as
with effect handlers disabled.

OCaml continuations are represented with a stack metadata object
holding the OCaml-level effect, exception, and return handlers, as
well as a pointer to the WasmFX continuation.

Resuming an OCaml continuation sets up the stack metadata object, and
then does a WasmFX \verb|resume| to the supplied continuation, with an
\verb|on| clause for the single tag \verb|$effect|.
If the computation performs an effect, control reaches the on clause
with the effect data and a new Wasm continuation, which is wrapped in
an OCaml meta-object and passed to the effect-handling clauses in the
OCaml-level structure.
Performance of an effect is then a \verb|suspend| instruction on the
single tag.

To implement OCaml's continue/discontinue features for
continuations, some additional information is freighted onto the
suspend return value. Full details can be found in the appendix.

When resume handlers are nested, and because a single static tag is
used, it becomes necessary to forward an effect operation.
Forwarding is also done with a single \verb|suspend| instruction: it
suspends the parent stack, and the engine delivers the effect to the
next enclosing handler.
The downside is that the WasmFX implementation defers the work that
the other implementations perform eagerly. After an effect has been
forwarded through $n$ handlers, resuming the continuation also
must resume successively through $n$ suspended frames.

Additional implementation complexities are discussed in the appendix.
For example, OCaml effects can be performed when no enclosing handler
is in effect, while in WasmFX, an unhandled \verb|suspend| causes a
trap that cannot be caught. JavaScript frames play the same role here,
and WasmFX forbids suspending across them. The use of WasmFX
\verb|switch| could recover constant-time resumption through nested
handlers, details also in the appendix.

\subsection{Kotlin}
\label{sec:implementation-kotlin}
Kotlin supports coroutines~\citep{ElizarovBAU21} at the language
level, and uses them pervasively throughout libraries. Functions
marked with the \verb|suspend| modifier are called ``suspend
functions'', and may be called only from other suspend functions. Many
built-in library functions may suspend, for example \verb|delay| will
pause the current coroutine by suspending it, and has the consequence
of putting it in a queue to resume again after a period of time,
given.

A type, \verb|Continuation<T>|, represents a coroutine in the API. It
stands for the rest of a coroutine's computation, waiting for a value
of type \verb|T|, and may refer either to a coroutine that has not
started yet or to a suspended one. Calling
\verb|Continuation<T>.resumeWith| resumes a coroutine with a provided
result, much as WasmFX continuations do.
User code can create and manipulate coroutines, e.g.\ with
\verb|createCoroutineUnintercepted|
(Fig.~\ref{fig:kotlin-coroutine-api}), which creates a coroutine
corresponding to the target object, given as a ``suspend lambda.''

\paragraph{Baseline: CPS + state machine}
\label{sec:kotlin-baseline}
In the baseline, the Kotlin compiler applies the
continuation-passing-style translation to all suspend functions. Each
suspend function receives an additional parameter (\emph{completion}),
for its caller's continuation.

A suspend function that contains suspension points in non-tail position is compiled into a state machine.
The body of the original function becomes a \verb|doResume| method,
split at every suspension point into states selected by a jump table inside a loop.
Before each call to another suspend function the continuation's ``state''
field is set to the function position that follows the call. After
the call, the returned value is checked: if it is
\verb|COROUTINE_SUSPENDED|, the function immediately returns the same,
so a suspension unwinds the entire call stack down to the point where
the coroutine was started or resumed. Otherwise the state machine
continues execution by switching to the next state. This state machine
is similar to the one used in Go.

A function whose only suspend call is in tail position is compiled as an ordinary
function that forwards its completion, and a suspend function
without suspend calls is compiled directly.

Resumption does not rebuild the stack: \verb|CoroutineImpl.resumeWith| calls \verb|doResume| of the innermost
continuation, which jumps to the saved state.

This scheme doesn't require special support from a runtime, but has
costs that are paid by all suspend functions, whether or not they
actually suspend: an allocation per suspend-function call,
linear-memory instead of locals for variables, a check and cast of
every suspend call's result, boxing of primitive data, and an
increase in code size due to the state machines and continuations
classes.

\paragraph{Suspend/resume implementation}

Kotlin's coroutine model maps closely onto WasmFX primitives, and so WasmFX compilation eliminates the overheads listed above: per-call allocations,
storing locals into fields and checks for the suspension marker.

A coroutine instance is created only at the boundary between ordinary and
suspending code.
Only then is \verb|cont.new| used to allocate a new Wasm stack, on which
the suspend lambda starts running when the coroutine is first resumed.
Within the coroutine, a call from one suspend function to another is a regular
Wasm \verb|call| on the coroutine's Wasm stack.

Some difficulty arises between the Kotlin high-level API and the
nature of WasmFX instructions. Specifically, the continuation creation
method, \verb|suspendCoroutineUninterceptedOrReturn(f)| performs a
notional suspension of the running coroutine to invoke the function
\verb|f| with the current continuation as argument. But \verb|f| may
or may not actually trigger that suspension, based on uses of the API.
In the WasmFX implementation, therefore, it was necessary to perform
WasmFX \verb|suspend| at a counter-intuitive point, and significant
complexity came from achieving this. Full details are in the appendix.

Kotlin coroutines are asymmetric: a suspended coroutine always gives
control back to whoever resumed it. A single tag therefore suffices, and \verb|switch|
(Sec.~\ref{sec:switch}) is of no use: scheduling decisions are made by
dispatchers in the code that runs between coroutines, so control
never transfers directly from one coroutine to another.

\section{Experiments}
\label{sec:experiments}

\subsection{Methodology}
\label{sec:methodology}

Our experiments span four producers (C, Go, Kotlin, OCaml) and three
engines (V8 15.1.0, Wasmtime 52.0.0 patched with a bespoke
stack-pooling allocator, and Wizard 26.3068). As support for garbage
collection is limited in Wasmtime and Wizard, our Go, Kotlin, and
OCaml experiments were carried out with V8, whereas the C experiments
were carried out across all three engines.

All experiments were carried out on a 16-core workstation with 11th
Gen Intel(R) Core(TM) i9-11900K @ 3.50GHz cores and 64 GiB of RAM
running Ubuntu 24.04.1. Experiments were configured to use only one
core at a time.

Each producer has its own existing approach to compiling concurrency
that we use as a \emph{baseline} for comparison with WasmFX. The C
baseline is Asyncify~\citep{asyncify}, a whole-program code
transformation pass in the Binaryen toolchain
(Sec.~\ref{sec:asyncify}). The Go and Kotlin baselines are based on
compilation to state machine representations
(Secs.~\ref{sec:go-impl}, ~\ref{sec:kotlin-baseline}), and the
OCaml baseline compiles to continuation-passing style (CPS)
(Appendix~\ref{sec:appendix-ocaml-cps}).

We implement a small set of \emph{microbenchmarks}
(Sec.~\ref{sec:microbenchmarks}) idiomatically in each language using
native control-flow abstractions, except in the case of C where we use
a home-grown \FiberC library (Sec.~\ref{sec:fiber-c}).

The benchmarks are designed to explore the raw cost of
context-switches, as well as performance in response to parameters
like stack size, and also more realistic performance as in the
presence of other computation.

In addition to the microbenchmarks, our experiments include several
\emph{macrobenchmarks} (Sec.~\ref{sec:macrobenchmarks}), which are
medium-sized programs representing more realistic workloads. We also
carried out additional experiments measuring binary sizes
(Sec.~\ref{sec:binarysize}), the performance of nested handlers
(Sec.~\ref{sec:nested}), and the performance of the \verb|switch|
instruction (Sec.~\ref{sec:switch}).

We used the \verb|hyperfine| tool~\citep{Hyperfine-repo} as a
benchmarking harness. As \verb|hyperfine| launches timed programs as
subprocesses, timings are end-to-end and include engine startup time.
We control for startup time in several different ways. For C, we
measured the end-to-end time that a zero-iteration microbenchmark runs
for. It took 2.4\,ms, while full-size runs for all our microbenchmarks
take 950\,ms or more, so startup represents less than 0.25\% of the
total benchmark time.
We also instrumented each C microbenchmark with internal timers to
double-check this finding.
For Go, Kotlin, and OCaml, we implemented internal timers inside the
microbenchmark implementations to exclude startup time entirely.
Note that in the garbage-collected languages, earlier experiments
can allocate memory that needs to be cleaned up during later
experiments, and benchmarking numbers for later experiments can
be affected.

The Go benchmarks \verb|itersum| and \verb|treesum| make use of Go
message-passing channels rather than directly passing data through
suspend and resume.

Finally, we also rewrote some of the context-switch-heavy
microbenchmarks directly in WebAssembly (using the textual WAT format)
to avoid high-level language overhead, and to obtain precise timings
of the WasmFX instructions on each engine.

\subsection{Microbenchmarks}
\label{sec:microbenchmarks}
We developed the following microbenchmarks to shed light on different
aspects of the suspend/resume instructions' performance:
\begin{itemize}
  \item \bm{itersum}: A shallow generator pattern that generates the
    first $n$ integers while the consumer sums them, yielding control
    back and forth on every value.
  \item \bm{treesum}: A deep generator that recursively explores a
    binary tree of depth $n$, yielding the leaf values to the
    consumer, which sums them.
  \item \bm{c10m}: A model of a server handling 10 million
    connections, with 10,000 allocated at a time. It performs fiber
    allocation and switching, but does no other computation.
  \item \bm{pi}: A monte-carlo calculation of pi, where each of 1000
    green-threads performs 5,000,000 iterations of the calculation,
    yielding control every 100,0000 iterations.
\end{itemize}
The \bm{itersum} and \bm{treesum} benchmarks implement identical
generator patterns except \bm{itersum} has a minimal captured call
stack consisting of one stack frame, while \bm{treesum} yields control
from within a call stack of depth $25$. Moreover, as
\bm{itersum} performs minimal computation between context-switches, it
is a proxy for the number of suspend/resume calls an engine can
perform per second.
The \bm{c10m} benchmark is a proxy for the cost of stack allocation
and deallocation, while \bm{pi} simulates a more realistic,
compute-intensive workload where green-threads yield control
periodically to a scheduler after performing a large number of
floating-point operations.

\begin{figure}
  \includegraphics[width=0.95\textwidth]{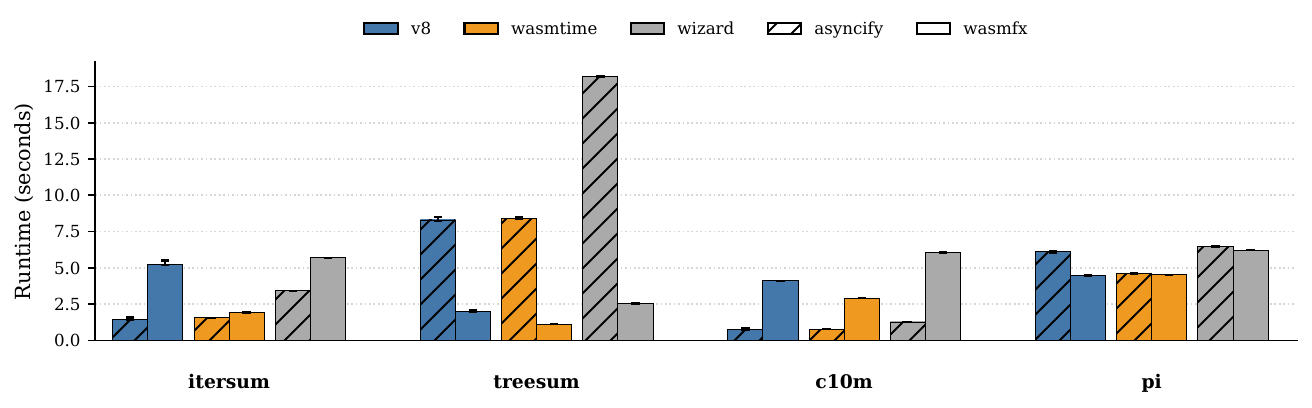}
  \caption{Absolute data for C microbenchmarks on V8, Wasmtime, and Wizard (median of 11 samples; error bars show the min and max observation).
  \label{fig:fiber-c-absolute}}
\end{figure}

\begin{figure}
  \includegraphics[width=0.9\textwidth]{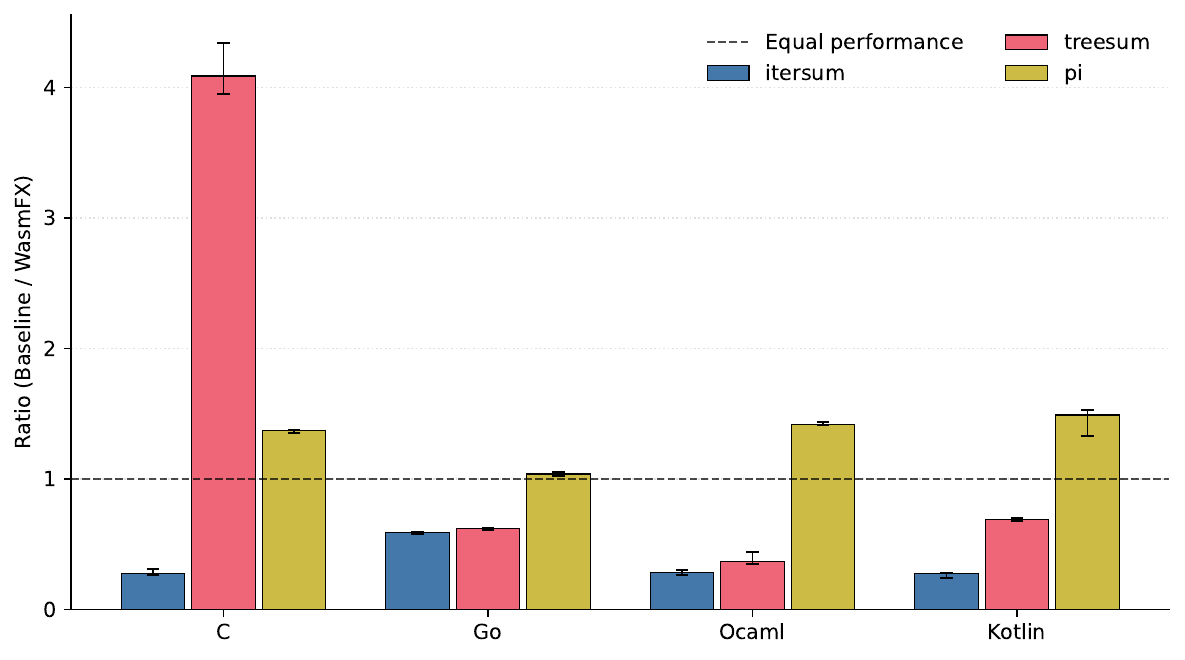}
  \caption{Relative speedup of WasmFX over each language baseline on V8 microbenchmarks (median of 11 runs; error bars show the ratio of max/min and min/max).
  \label{fig:relative-speedup}}
\end{figure}

The results of our microbenchmark experiments are presented across
Figures~\ref{fig:fiber-c-absolute} and~\ref{fig:relative-speedup}. All
results are taken from the median of 11 timed runs, obtained following
3 warmup runs. We begin by discussing the C microbenchmark results in
Fig.~\ref{fig:fiber-c-absolute} (through which we will motivate our
analysis of the full results across all four producers in
Fig.~\ref{fig:relative-speedup}).
Fig.~\ref{fig:fiber-c-absolute} presents the absolute execution
times for the C microbenchmarks across V8, Wasmtime, and Wizard.
The compilation and engine settings for this experiment are
described in Appendix~\ref{app:c-flags}.
We
now analyse each microbenchmark result in terms of the performance
factors underlying their design.

\label{sec:itersum}
\paragraph{Switching cost and overhead}
\begin{table}[]
  \begin{tabular}{cc|ccc}
     & & \multicolumn{3}{c}{Cycle time (ns)} \\
    Setting & Mode & V8 & Wasmtime & Wizard \\
    \hline
    \texttt{WAT} & WasmFX & 33 & 11 & 14 \\
    \FiberC & WasmFX & 52 & 15 & 55 \\
    \FiberC & Asyncify & 14 & 14 & 32 \\
    \hline
  \end{tabular}
  \caption{Absolute cycle times.  \label{tab:cycle-times}}
\end{table}
As described in Sec.~\ref{sec:microbenchmarks}, \bm{itersum} executes
100,000,000 pairs of suspend/resume instructions while performing
minimal computation between them. Therefore, one would expect the
overhead of suspend/resume to be the dominant factor in its execution
time. To test this, we handcoded \bm{itersum} directly in Wasm and
measured the execution time of a single iteration (cycle) of
\bm{itersum}, consisting of 9 instructions including suspend and
resume, across all three engines.
We report the results in Table~\ref{tab:cycle-times}, alongside the
execution time for a single cycle of \bm{itersum} when compiled from C
via Asyncify and WasmFX. The \texttt{WAT} row of the table shows that
execution of a pair of suspend/resume instructions on Wasmtime is
significantly cheaper than on V8 or Wizard.
The second and third rows then respectively show the overhead of
compiling \bm{itersum} from C via WasmFX, and the cost of the Asyncify
operations corresponding to suspend/resume across each engine. These
figures check out against the results in
Fig.~\ref{fig:fiber-c-absolute}, where we see that \bm{itersum}
compiled via WasmFX is significantly slower than Asyncify (baseline)
on the V8 and Wizard engines, while being on a par to Asyncify on
Wasmtime. We will see that stack-switching has a fixed cost which
exceeds the administrative cost introduced by the Asyncify
transformations on examples as small as \bm{itersum}; for larger
benchmarks, the cost of stack-switching stays constant while Asyncify
pays noticeably for additional stack frames and local variables.

\paragraph{Stack allocation}
The \bm{c10m} results in Fig.~\ref{fig:fiber-c-absolute} show that the
\verb|cont.new| instruction is relatively expensive compared to its
analogous Asyncify operation, as it involves potentially interacting
with the memory subsystem of the host in order to allocate stack space
for the new continuation. In Wasmtime, executing \verb|cont.new|
entails interacting with the resource store of its Rust execution
engine (Sec.~\ref{sec:wasmtime}), while in V8 it requires two
relatively expensive system calls (Sec.~\ref{sec:v8}).

\label{sec:pi}
\paragraph{Computation-heavy workloads}
The \bm{pi} microbenchmark simulates a macrobenchmark-like workload by
allowing sequential computation (not context-switching) to dominate
execution time. Therefore, even though the raw cost of
context-switching is higher for WasmFX than for Asyncify (see
Table~\ref{tab:cycle-times}), one would expect similar performance
between WasmFX and Asyncify in \bm{pi} as the cost of
context-switching is amortised over a large number of floating-point
operations. Indeed, in Fig.~\ref{fig:fiber-c-absolute} we actually see
that WasmFX slightly outperforms Asyncify on \bm{pi} across all three
engines.

\newpage
\begin{figure}
  \includegraphics[width=0.48\textwidth]{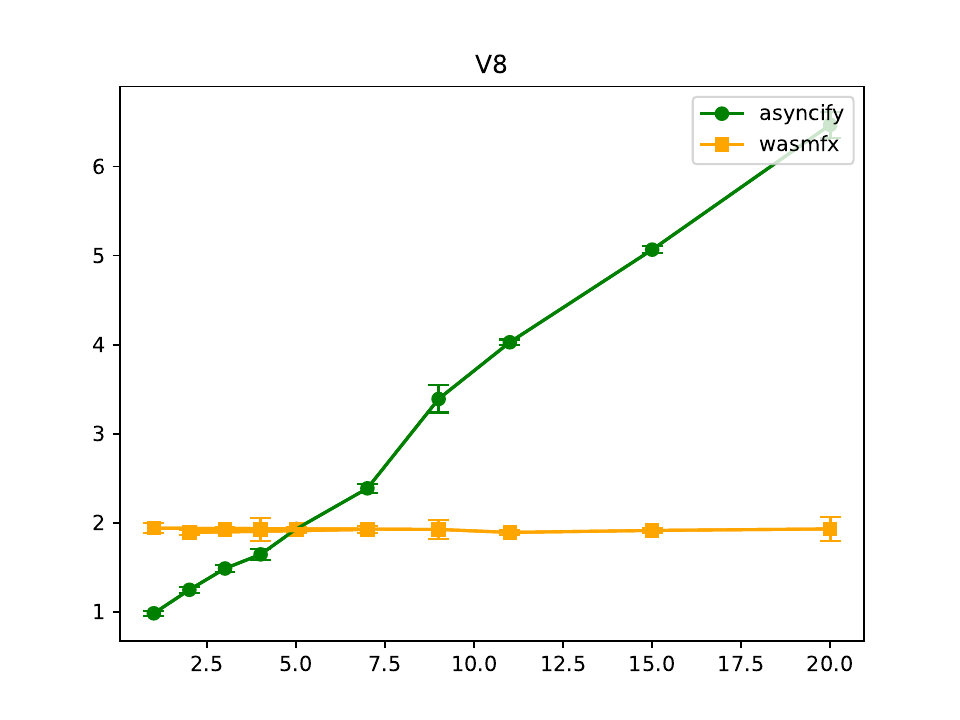}
  \includegraphics[width=0.48\textwidth]{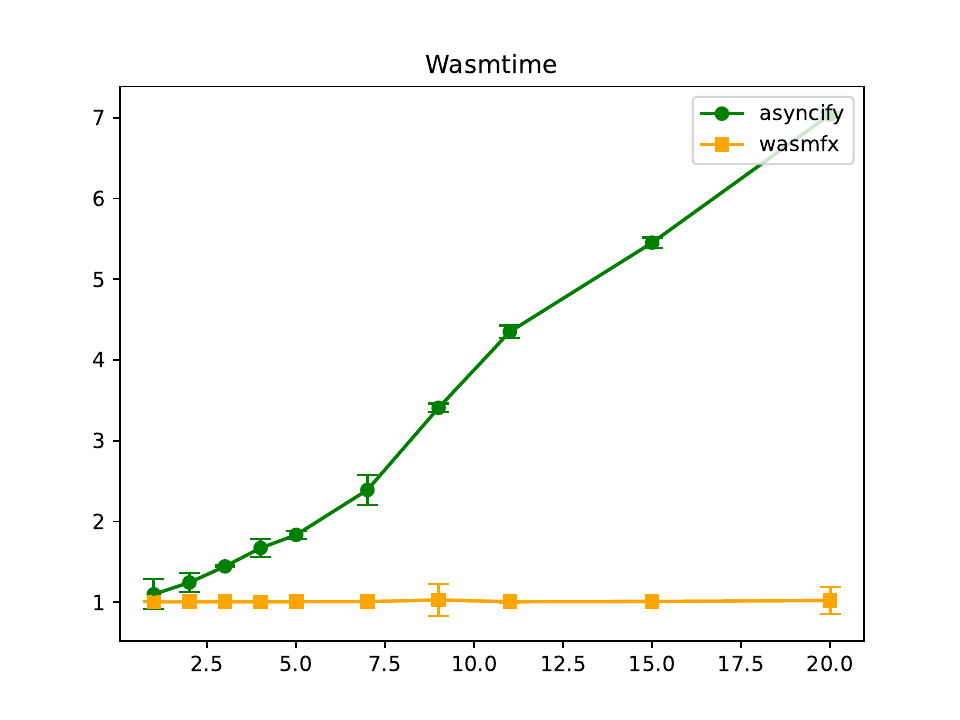}
  \caption{Benchmark time vs. stack depth for V8 and Wasmtime, showing
    crossover point between Asyncify and WasmFX. Error bars show standard-deviation.
  \label{fig:depth-results}}
\end{figure}

\begin{figure}
  \includegraphics[width=0.47\textwidth]{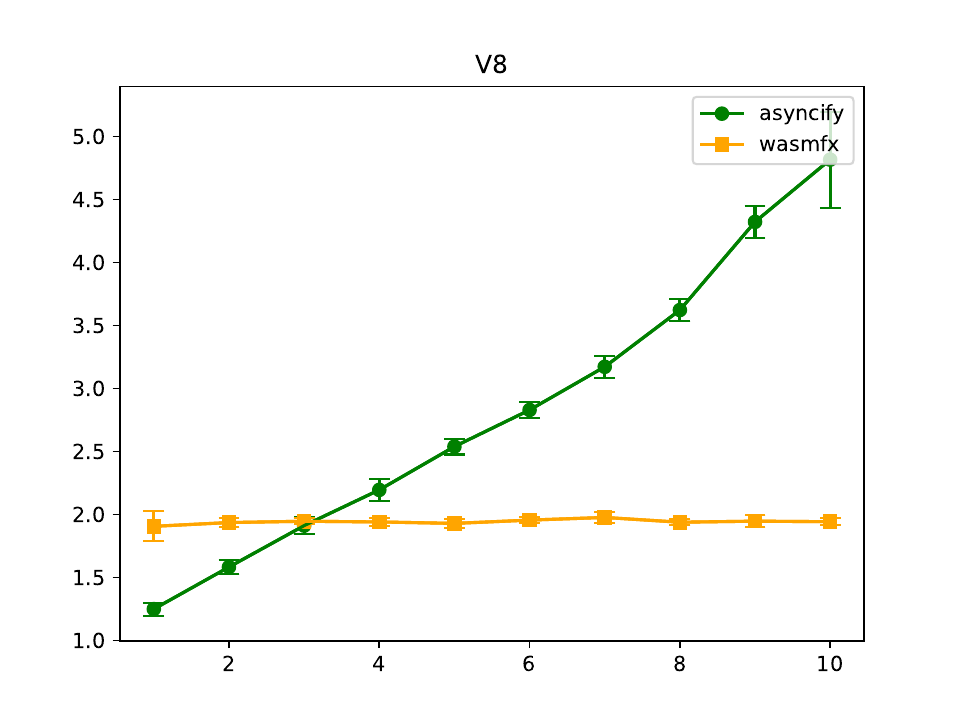}
  \includegraphics[width=0.47\textwidth]{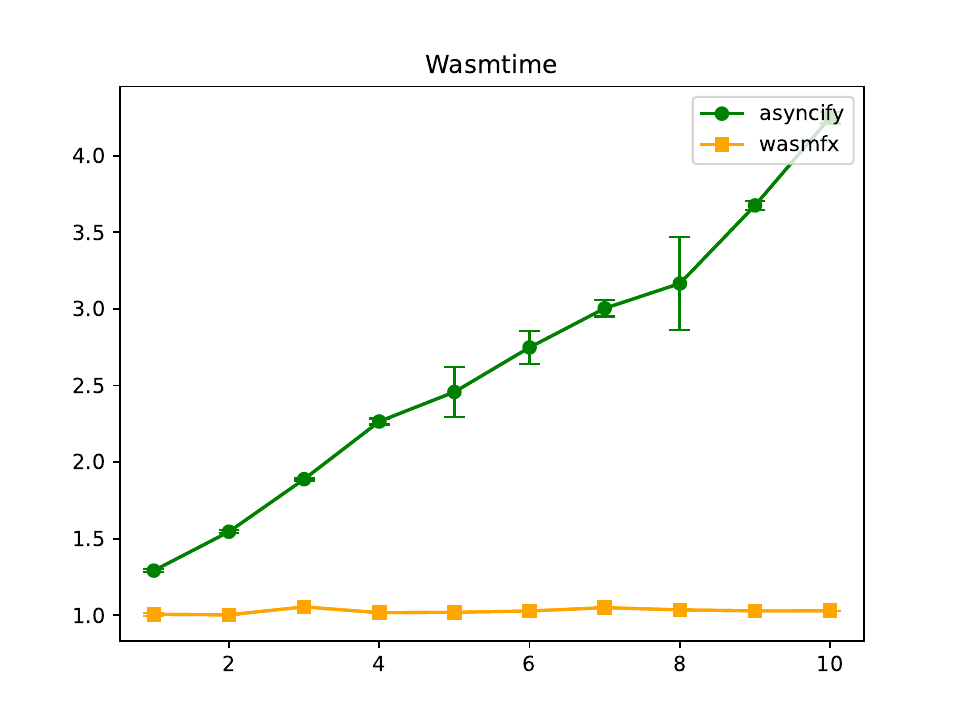}
  \caption{Effect of stack depth size on benchmark execution time with 6
    function arguments per stack frame.
  \label{fig:depth-results-heavy}}
\end{figure}

\label{sec:treesum}
\paragraph{Stack depth}
The \bm{treesum} benchmark constructs a deep call-stack and is the
only one where WasmFX significantly outperforms Asyncify. More
specifically, \bm{treesum} works by creating a complete binary tree of
depth $n$, traversing it recursively, and suspending only at leaves so
that the stack has exactly $n$ frames (consisting of a single pointer,
the tree node) when suspend occurs.
We carefully prevented tail-call elimination optimisations by placing
a trivial but unoptimised computation after the two recursive calls.
In Fig.~\ref{fig:fiber-c-absolute}, \bm{treesum} is run with a stack
consisting of 25 frames, and we see that WasmFX outperforms Asyncify
by 4--8x across all three engines. This is because the cost of
switching stacks in WasmFX is nearly constant with respect to the
depth of the stack, while Asyncify pays a substantial penalty per
additional stack frame.
We illustrate this effect by varying the depth of the call stack in
\bm{treesum} in Fig.~\ref{fig:depth-results}, showing that the
crossover point between Asyncify and WasmFX occurs at 5--6 stack
frames on V8, and 1--2 stack frames on Wasmtime, where the frames
consist only of an i32 parameter and result. The difference in
crossover points are primarily due to the higher fixed cost of
stack-switching in V8. A realistic scenario in which a deep call stack
occurs is when a concurrent scheduler is placed near the top of the
call hierarchy.
In addition to stack depth, we also investigate the effect of total
stack \emph{size} on execution time by writing a \texttt{WAT} program
that contains $k$ local variables per stack frame. Results for $k = 6$
are shown in Fig.~\ref{fig:depth-results-heavy}, which shows WasmFX
outperforming Asyncify at just 3 frames in V8 and even on the first
frame for Wasmtime.

\paragraph{Comparing producers.}
We now compare microbenchmarks across different producers.
Fig.~\ref{fig:relative-speedup} shows the relative speedup of WasmFX
over each language baseline on V8, computed as the ratio of the median
execution time of the baseline to WasmFX's.
A value greater than 1 indicates that WasmFX outperforms the baseline,
whereas a value less than 1 indicates that the baseline outperforms
WasmFX.
The dotted line on the chart indicates parity in performance.
We omit results for the \bm{c10m} benchmark for Go, Kotlin, and OCaml
as we implement a specific version of it from the \texttt{libmprompt}
C/\cpp library~\citep{libmprompt} that indexes the C stack
directly---which is not readily possible in memory-safe languages.
The configurations the experiments were ran with are described
in Appendix~\ref{app:ocaml-config}.

As expected, WasmFX underperforms all language baselines on
\bm{itersum} due to the higher overhead of context-switching on V8
compared to the various program transformations performed by the
baselines, as discussed in Sec.~\ref{sec:itersum}.
More surprisingly, WasmFX does not outperform the baselines on
\bm{treesum} for Go, Kotlin, or OCaml, despite the quite different C
results and our analysis of stack depth as a performance factor in
Sec.~\ref{sec:treesum}. We suspect that this is because idiomatic
implementations of \bm{treesum} in these languages are subject to
tail-call elimination optimisations that drastically reduce the depth
of the call stack for the baseline implementations.
WasmFX outperforms the baselines on \bm{pi} on Go, Kotlin, and OCaml,
both because the amortised cost of context-switching is negligible
with respect to the total execution time of this benchmark, as
discussed in Sec.~\ref{sec:pi}, and because the CPS and state-machine
transformations performed by the baselines both incur additional
administrative overhead as computational load increases.

\paragraph{Multiple nested handlers}
\label{sec:nested}

\begin{figure}
  \includegraphics[width=0.47\textwidth]{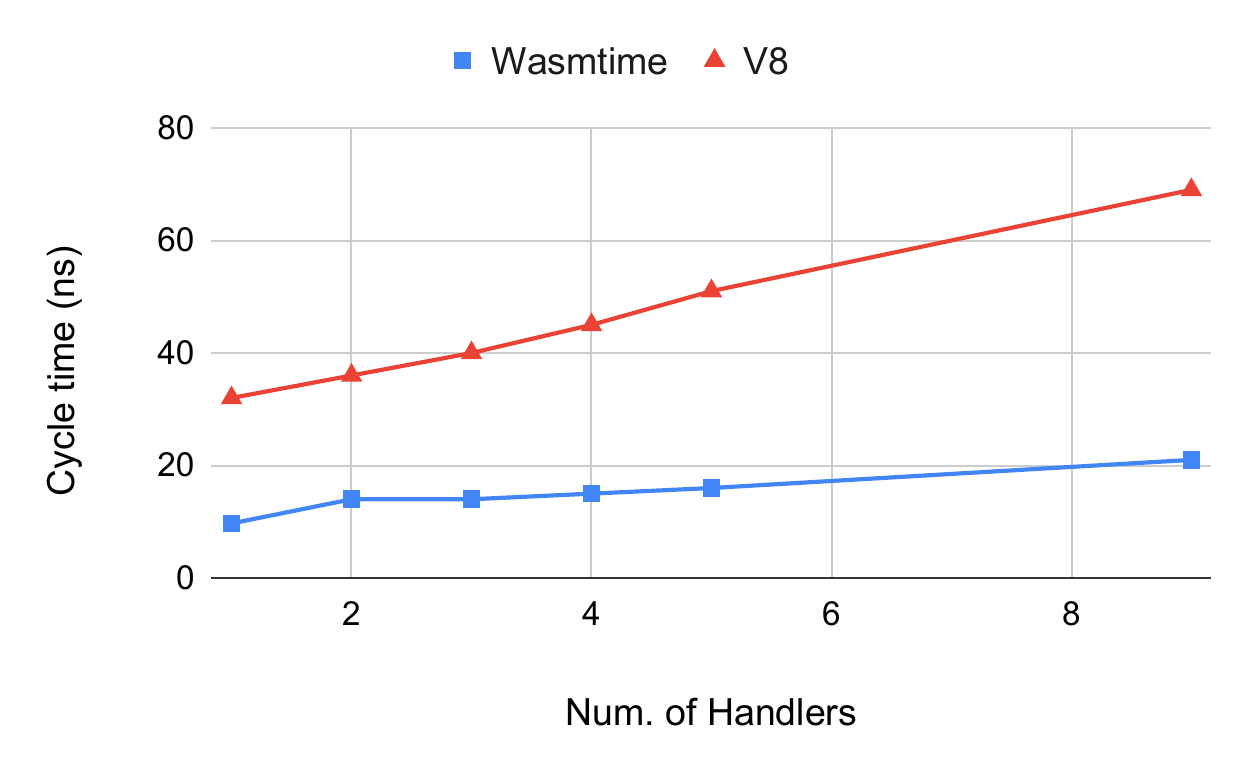}
  \caption{Cycle timing for suspend--resume cycles with extra intermediate resume handlers.
  \label{fig:multi-handlers}}
\end{figure}

WasmFX supports multiple tags and multiple nested handlers.
For example, a producer might use one tag to implement green-threads
and a different one to implement generators such that the
corresponding language primitives can yield values from generator to
consumer while triggering green-thread switches without interfering
with each other.
We study the performance cost of using multiple nested handlers via a
series of generated \verb|WAT| programs, each of which installs an
outermost resume handler for a tag \verb|$tag1| that calls into a
stack of functions each installing handlers for successive distinct
tags up to some \verb|$tag|$N$.
The innermost function then suspends on the original \verb|$tag1|,
forcing the engine to search the full handler stack.
Varying the number of distinct tags installed before \verb|$tag1|
allows us to measure the per-frame cost of multi-handler stacks. The
results are shown in Fig.~\ref{fig:multi-handlers}. They
show that the overhead of an unused handler is in the small number of
nanoseconds for V8 and Wasmtime.

\paragraph{Symmetric switching}
\label{sec:switch}
As discussed at the end of Sec.~\ref{sec:designw}, the WasmFX proposal
also includes a \verb|switch| instruction that symmetrically switches
from one context to another by exchanging the current stack with
another one. In some concurrent programming scenarios, yielding
directly between fibers may be preferable to yielding to a scheduler
that then resumes the next fiber, as the latter incurs an additional
context-switch. We investigate whether this provides a performance
improvement by implementing a backend for our \FiberC library using
the \verb|switch| instruction. The results are displayed in
Table~\ref{tab:suspend-resume-switch}, where the \verb|switch|
implementation of \bm{itersum} performs two \verb|switch| instructions
in place of a single \verb|suspend|/\verb|resume| pair, while \bm{pi}
performs direct context switches between fibers, and \bm{roundrobin}
is \bm{pi} stripped of its sequential computation. Using
\verb|switch| exhibits the performance improvement one might expect on
\bm{roundrobin} with V8.
The Wizard result for \bm{roundrobin} is a performance bug as its absolute
execution time for the \verb|suspend|/\verb|resume| implementation is
consistently around 140 seconds across the 11 sampling runs. In contrast,
every other engine and benchmark combination runs in under 10 seconds.
We primarily attribute the unexpectedness of these results
to different levels of
\verb|switch|-specific optimisations in each engine.

\begin{table}
\begin{tabular}{lrrr}
  Benchmark & V8 & Wasmtime & Wizard \\
  \hline
  \bm{roundrobin} & 125\% & 98\% & 1425\% \\
  \bm{pi} & 73\% & 95\% & 102\% \\
  \bm{itersum} & 60\% & 38\% & 37\% \\
  \hline
\end{tabular}
\caption{Relative speedup of the switch instruction, compared to suspend/resume.
\label{tab:suspend-resume-switch}}
\end{table}
\subsection{Macrobenchmarks}
\label{sec:macrobenchmarks}

While microbenchmarks enable close scrutiny of specific bottlenecks
and costs, they rarely provide an accurate model of the kind of
workloads in real-world production software where context-switching
may or may not be a crucial bottleneck.
We extend our performance study with two C macrobenchmarks and the
compose-multiplatform macro benchmark suite for Kotlin.
We ran the C benchmarks against the Wasmtime engine (they both rely on
WASI 0.2 for system interaction, which is not supported by V8 or
Wizard).
We ran the Kotlin benchmarks on V8.

\paragraph{Memcached}

Memcached is an established memory-caching server written in C with
pthreads, comprising around 50,000 lines of code. We selected it as a
macrobenchmark because it consists of a moderate amount of code, is
written in a concurrent style, and has meaningful performance
characteristics to measure. We used ChatGPT
to assist in implementing the necessary pthread interface on top of
our \FiberC interface (see Sec.~\ref{sec:fiber-c} for details).

Using a pthread-based program for this experiment has pros and cons.
On the one hand, it is an established interface for concurrent
programming in C, allowing direct-style I/O in each thread.
On the other hand, it has heavyweight thread-interaction primitives
that are not really needed in WebAssembly code, which today always
executes in a single thread.
The cost of managing data structures like pthread mutexes and
condition variables somewhat dilutes our results relative to what
might be achieved with interaction primitives purpose-built for
lightweight fibers.

To measure the performance of the compiled programs, we created a load
driver written in C which uses the epoll non-blocking interface to
open a specified number of simultaneous connections (over the loopback
interface) to a single memcached process, and sends a mixture of
get/set requests in the memcached protocol over a set of 10,000 keys.
For the reported experiments, a mixture of half get requests, half set
requests were used, where get requests took place only on keys that
were previously set.
The load is sustained for 10 seconds.
The load driver pipelines requests, sending 64 in a batch before
reading and checking responses.
Figure~\ref{tab:memcached-results} tabulates the results.

\begin{table}[]
\begin{tabular}{cccc}
Simultaneous Connections & Asyncify & WasmFX \\
\hline
64 & 99,515 & 99,531 \\
128 & 199,220 & 197,833 \\
256 & 387,670 & 394,138 \\
512 & 361,624 & 435,542 \\
600 & 358,195 & 407,029 \\
700 & 338,843 & 388,653 \\
800 & 302,452 & 370,822 \\
900 & 300,621 & 331,846 \\
\hline
\end{tabular}
  \caption{Memcached operations per second  \label{tab:memcached-results}}
\end{table}

\paragraph{httpserver}

The httpserver benchmark is a simple HTTP server that responds to GET
requests with a static string. It was ported to C from the OCaml
version of \citet{Sivaramakrishnan21}.
Following typical server benchmarking practice, we seek to determine
the load level at which the server can handle gracefully without
overloading; to that end we use a load-driver (the open-source
\verb|wrk2|) to steadily issue a desired number of requests per
second.
We use a parameter sweep, increasing the offered load while the server
is capable of serving the vast majority of the served traffic. The
last load level where the server keeps up is considered its limit. The
latency measurements up to and including that load level are the
crucial ones.
Both typical and tail latencies are useful to compare. Results of this
experiment are shown in Table~\ref{tab:httpserver-load-test}. It is
apparent that WasmFX on our benchmarking machine handles load up to
160k req/sec with consistent latency; Asyncify handles load up to 140k
req/sec with very similar mean latency and standard-deviation. Max
latencies are necessarily noisier, but do not exhibit substantial
difference through the appropriately-loaded zones.

A common problem in this kind of experiment is hysteresis, where
measurements at a given load level may be affected by previous
activity in an already-running server. For this server, though, we
observed no significant difference running at a certain load level in
a fresh process versus one that has already undergone some
experiments. The server has no significant in-process or file system
cache (the result document is purely in-memory).

\begin{table}
\newcommand{\asyncPercent}[1]{\httpheat{99.89}{74.44}{#1}}
\newcommand{\asyncMean}[1]{\httpheat{0.87}{1070.0}{#1}}
\newcommand{\asyncStddev}[1]{\httpheat{0.47}{975.95}{#1}}
\newcommand{\asyncMax}[1]{\httpheat{2.1}{5840.0}{#1}}
\newcommand{\wasmPercent}[1]{\httpheat{99.9}{85.58}{#1}}
\newcommand{\wasmMean}[1]{\httpheat{0.87}{501.58}{#1}}
\newcommand{\wasmStddev}[1]{\httpheat{0.49}{906.84}{#1}}
\newcommand{\wasmMax}[1]{\httpheat{2.1}{5220.0}{#1}}
\begin{tabular}{r|rrrr|rrrr}
  \multicolumn{5}{c|}{ Asyncify} &	\multicolumn{4}{c}{ WasmFX} \\
  \multicolumn{2}{c}{ Load (req/sec)}  & \multicolumn{3}{c|}{Latency (ms)} & \multicolumn{1}{c}{ Load (req/sec)}  & \multicolumn{3}{c}{Latency (ms)} \\
  offered	& achieved \% & mean	&std dev	& max	&		achieved	\%	& mean	& std dev	& max\\
  \hline
20,000 & \asyncPercent{99.89} & \asyncMean{0.95} & \asyncStddev{0.47} & \asyncMax{2.10} & \wasmPercent{99.88} & \wasmMean{0.97} & \wasmStddev{0.49} & \wasmMax{2.10}\\
40,000 & \asyncPercent{99.89} & \asyncMean{1.11} & \asyncStddev{0.59} & \asyncMax{2.63} & \wasmPercent{99.89} & \wasmMean{1.10} & \wasmStddev{0.58} & \wasmMax{2.44}\\
60,000 & \asyncPercent{99.89} & \asyncMean{1.17} & \asyncStddev{0.61} & \asyncMax{3.01} & \wasmPercent{99.88} & \wasmMean{1.13} & \wasmStddev{0.62} & \wasmMax{2.95}\\
80,000 & \asyncPercent{99.88} & \asyncMean{1.08} & \asyncStddev{0.58} & \asyncMax{3.57} & \wasmPercent{99.90} & \wasmMean{1.15} & \wasmStddev{0.62} & \wasmMax{3.65}\\
100,000 & \asyncPercent{99.89} & \asyncMean{0.87} & \asyncStddev{0.48} & \asyncMax{4.59} & \wasmPercent{99.89} & \wasmMean{0.87} & \wasmStddev{0.50} & \wasmMax{3.43}\\
120,000 & \asyncPercent{99.89} & \asyncMean{1.08} & \asyncStddev{0.62} & \asyncMax{4.88} & \wasmPercent{99.89} & \wasmMean{0.92} & \wasmStddev{0.52} & \wasmMax{5.00}\\
140,000 & \asyncPercent{99.89} & \asyncMean{1.15} & \asyncStddev{1.24} & \asyncMax{17.87} & \wasmPercent{99.89} & \wasmMean{1.06} & \wasmStddev{0.60} & \wasmMax{4.45}\\
160,000 & \asyncPercent{92.91} & \asyncMean{251.9} & \asyncStddev{728.63} & \asyncMax{3490.} & \wasmPercent{99.89} & \wasmMean{1.11} & \wasmStddev{0.91} & \wasmMax{7.01}\\
180,000 & \asyncPercent{82.46} & \asyncMean{679.4} & \asyncStddev{914.73} & \asyncMax{5400.} & \wasmPercent{94.56} & \wasmMean{193.76} & \wasmStddev{533.25} & \wasmMax{2670.}\\
200,000 & \asyncPercent{74.44} & \asyncMean{1070.0} & \asyncStddev{975.95} & \asyncMax{5840.} & \wasmPercent{85.58} & \wasmMean{501.58} & \wasmStddev{906.84} & \wasmMax{5220.}\\
  \hline
  \end{tabular}
  \caption{\texttt{httpserver} response as a function of offered load.
  Run with \texttt{wrk2}, 2 threads, 10 connections.
  \label{tab:httpserver-load-test}}
\end{table}

\begin{figure}
  \includegraphics[width=0.47\textwidth]{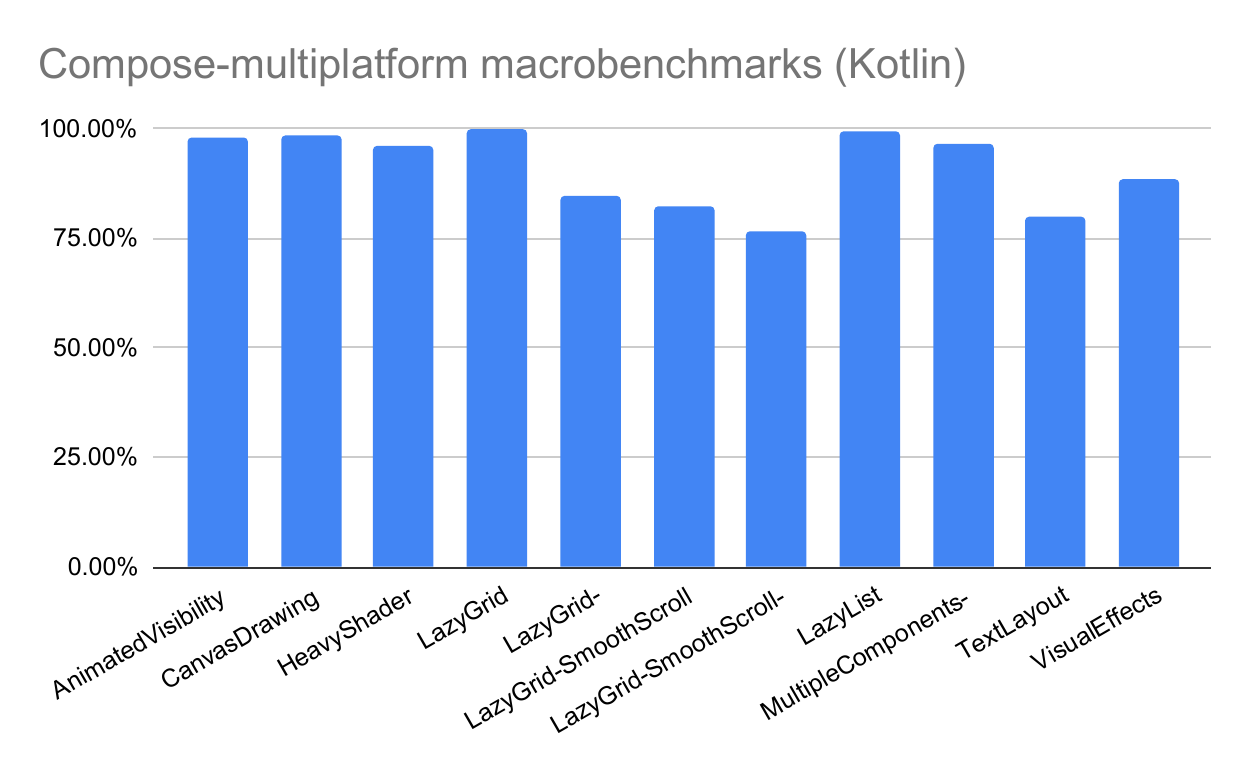}
    \caption{Speedup for benchmarks in the compose-multiplatform suite
      \label{fig:compose-multiplatform} }
\end{figure}

\paragraph{Compose-multiplatform}
The compose-multiplatform
library~\citep{compose-multiplatform-benchmarks} is a framework for
building UIs in Kotlin for mobile and web applications, and it comes
with its own suite of benchmarks, which perform rendering activities
in a headless mode.
The speedup of these benchmarks on WasmFX as compared to the Kotlin
baseline compilation is shown in Fig.~\ref{fig:compose-multiplatform}.
None of the benchmarks has improved speed in our experiments; some
show no slowdown, and others show a noticeable slowdown, down to 76\%
of the speed of the baseline.

\subsection{Binary size}
\label{sec:binarysize}

Table~\ref{tab:binary-sizes} shows binary sizes for each of the C
benchmarks. In each case, the WasmFX version is smaller.
Microbenchmarks may have a disproportionate amount of
non-interruptible library code, so the savings are expected to be
smaller there.
The macrobenchmark memcached is the most significant example here,
being a real program that was ported to use the \FiberC interface.

\begin{table}[]
\begin{tabular}{lccc}
  Name & Asyncify (bytes) & WasmFX (bytes) & \% smaller \\
\hline
\bm{itersum} & 31,945 & 25,721 & 20\% \\
\bm{treesum} & 32,767 & 26,160 & 19\% \\
\bm{pi} & 30,660 & 25,799 & 16\% \\
\bm{c10m} & 30,618 & 25,504 & 17\% \\
\bm{httpserver} & 40,775 & 33,079 & 19\% \\
\bm{memcached} & 367,358 & 226,264 & 38\% \\
\hline
\end{tabular}
\caption{Binary sizes for benchmarks compiled with Asyncify and WasmFX.
  \label{tab:binary-sizes}}
\end{table}

\section{Related Work}
\label{sec:related}

\emph{Effect handlers elsewhere.}
OCaml~\cite{Sivaramakrishnan21}, Pyro~\cite{BinghamCJOPKSSH19}, and
Unison~\cite{Unison26} are three notable industrial-strength
programming languages with builtin support for effect
handlers. Numerous experimental programming languages implement effect
handlers in various forms, e.g. the standard \citet{PlotkinP13}-style
handlers are implemented by Eff~\cite{BauerP15},
Flix~\citep{MadsenL25}, Helium~\cite{BiernackiPPS18},
Koka~\citep{Leijen17a}, and Links~\cite{HillerstromL16}, whereas
languages such as Effekt~\cite{BrachthauserSO20b} and
Lexa~\cite{MaGLZ24} build in lexical handlers that binds operation
invocations to particular handlers (not necessarily the innermost),
whilst Frank~\cite{LindleyMM17} offers $n$-ary handlers which allows
handling of multiple computations simultaneously.
There exists a multitude of library implementations of effect handlers
too; some notable low-level ones are cpp-effects~\cite{GhicaLBP22},
libhandler~\cite{Leijen17b}, libmprompt~\cite{libmprompt}, and
libseff~\cite{Alvarez-Picallo24} for C/\cpp{}.

\emph{Benchmarking continuations.}  Each of the aforementioned
implementations include performance studies. More general studies on
implementation strategies for continuations and stacks date back to
\citet{Appel87} who reports performance improvements in heap-allocated
continuations over stack-allocated ones under a generational garbage
collector, and \citet{ClingerHO88} who benchmark four different
implementation strategies for continuations in Scheme. Additional work
in this tradition includes \citet{AppelS96}, and
\citet{ClingerHO99}. More recently, \citet{FarvardinR20} study six
modern implementation strategies to supply a detailed list of
trade-offs between them, in which CPS transformation ranks first for
ease of implementation but lower in sequential performance.

\emph{Benchmarking Wasm.}  Browser vendors and Wasm engine
implementors have developed a range of general performance
benchmarking tools for Wasm, such as JetStream~3~\citep{jetstream3}, a
benchmark suite for web browser performance focusing on JavaScript
and Wasm, and Sightglass~\citep{sightglass}, a benchmark suite and
toolkit for Wasmtime.  Academic efforts include the WABench benchmark
suite for standalone Wasm runtimes~\citep{Wang22}, the Wasm-R3 tool
for generating Wasm benchmark via a record-and-replay
mechanism~\citep{BaekGS0TRP24}, and the Wasure benchmarking
toolkit~\citep{CarissimiT26}.  \citet{JangdaPBG19} compares Wasm
performance to native code.

\section{Conclusions and Future Work}
\label{sec:conclusion}

We have fully implemented WasmFX in three engines (V8, Wasmtime,
Wizard) and WasmFX backends for four producers (C, Go, Kotlin, OCaml).
We carried out a broad evaluation of WasmFX by comparing baseline
implementations, based on monolithic transformations, against WasmFX
backends for each producer.
There is still ample potential for optimisation, but the overall
results are positive.
For C, binary sizes are typically 15--40\% smaller with WasmFX.
In macrobenchmarks the performance difference between WasmFX and
the baselines is typically negligible across all engines.
Microbenchmarks expose optimisation opportunities for engines and
producers.
Tight context-switching loops are faster in Asyncify than WasmFX in V8
and Wizard. In Wasmtime, hand-coded WasmFX loops are in fact slightly faster than \FiberC Asyncify, illustrating what is possible.
In all three engines continuation allocation is substantially slower
in WasmFX than Asyncify. We expect this to only be noticeable in
contrived microbenchmarks as most programs only spend a tiny fraction
of their time allocating fresh continuations.
Our experiments with \verb|switch| show that it can offer performance
improvements on artificial microbenchmarks, but it is unclear that it
is helpful in practice.
Performance scales much better in WasmFX than Asyncify with increase
in stack depth or stack frame size, across all engines.
The results for garbage-collected languages are more preliminary, and
primarily restricted to V8, as it is the only one of the three engines
with a mature garbage collector implementation.
Across a range of macrobenchmarks in Kotlin, we typically see a small
slowdown of WasmFX compared to the baseline.
Nonetheless, there is scope for improvement in the stack switching
implementation for V8.
Indeed, in a throw-away agentic programming experiment we saw a 2x
performance improvement on the itersum benchmark in V8 after the AI
applied a series of bespoke optimsations including inlining library
calls and caching the handler.

We finish by outlining several directions for future work.

\paragraph{Growable stacks and stack management.}
Preliminary experiments indicate that enabling the growable stacks
option in V8 has negligible impact on performance in any of our
existing benchmarks.
However, a more thorough investigation is in order as our benchmarks
are not designed to exercise stack growth.
Moreover, supporting segmented stacks introduces additional complexity
whose cost should be properly assessed.
More generally, we would like to explore the pros and cons of the full
range of stack management strategies in the context of WasmFX.

\paragraph{Caching.}
A typical producer invokes a single handler repeatedly, often using
the same tag.
In our throw-away agentic programming experiment with V8 we saw
substantial performance improvements through caching a specific
handler.
We would like to explore generalising this idea.

\paragraph{First-class tags.}
One limitation of the OCaml WasmFX backend is that although OCaml
itself support effect handlers with multiple tags, these are not
mapped onto tags in WasmFX.
This is partly because OCaml's tags (effects in OCaml) are generative.
We would like to explore an implementation of an extension of WasmFX
with first-class tags, which could enable a more direct implementation
of OCaml effect handlers, and similar abstractions in other high-level
languages, possibly enabling performance improvements.
First-class tags also provide a way to encode named or lexical
handlers: the handler generates tags when installed and passes them to
the continuation for later use.

\bibliographystyle{ACM-Reference-Format}
\bibliography{wasmfx}

\clearpage

\appendix

\section{Fiber C}

\label{sec:appendix-fiber-c}

To use C as a source language for benchmarking, we have
developed a small library, named \FiberC, which provides an interface
for direct-style cooperative concurrent programming based on a single
universal control effect~\cite{Filinski94}. This library enables us to
instantiate each source program
either one using WasmFX instructions or using the Asyncify API.
The library offers the operations shown in
Fig.~\ref{fig:appendix-fiber-c-interface}.

\begin{figure}
  \begin{verbatim}
  fiber_t fiber_alloc(fiber_entry_point_t entry);
  void fiber_free(fiber_t fiber);
  void* fiber_yield(void *arg);
  void* fiber_resume(fiber_t fiber, void *arg, fiber_result_t *status);
  \end{verbatim}
\caption{Operations of the \FiberC interface. \label{fig:appendix-fiber-c-interface}}
\end{figure}
The \verb|fiber_alloc| and \verb|fiber_free| operations create and
destroy a fiber object. A new fiber is given a function pointer at
which to start work. The \verb|fiber_resume| switches control to a
given fiber, passing an argument and receiving both a user payload
(the \verb|void*| return value), and a status out-parameter which
indicates whether the fiber has exited, encountered an error, or is
still resumable.
The \verb|fiber_yield| suspends the current executing fiber, yielding
control and passing the payload \verb|arg| to its immediate enclosing
instance of \verb|fiber_resume|. The caller of \verb|fiber_resume|
must inspect the status value to determine the validity of the
returned payload.

\paragraph{Baseline: Asyncify}
\label{sec:appendix-syncify}
The baseline implementation of \FiberC uses the Asyncify
transformation, a part of the Binaryen toolchain~\cite{Binaryen-repo}.
Asyncify transforms arbitrary Wasm code into an equivalent state
machine form, enabling the code to unwind and rewind the execution
stack at bespoke suspension points in the original source
program~\cite{asyncify}, which are identified by uses of the Asyncify
API. For example, \verb|fiber_yield| internally calls the primitive
\verb|asyncify_start_unwind| to start suspending the current context.
The state machine then performs some administrative work to spill the
live variables to a designated heap-allocated structure.
To reinstate a captured continuation, similar \emph{rewind} primitives are used.
The state machine restores the
context by replaying the entry point function provided to
\verb|fiber_alloc|, in each frame Asyncify copies the live variables
from the heap structure back onto the Wasm stack.

Our experiments bear out that Asyncify has a linear cost for
context-switches that depends on the size of the stack (number of
frames or overall data size).

\paragraph{Suspend/resume implementation}

The suspend/resume implementation of \FiberC implements \verb|fiber_resume|
with a WasmFX \verb|resume| instruction and \verb|fiber_yield| to a
WasmFX \verb|suspend| instruction using a single tag
\verb|$Yield (param i32) (result i32)|. Here, we use the fact that
clang translates \verb|void*| to \verb|i32| in Wasm.

The overhead of context-switching with the WasmFX backend can be
constant irrespective of stack depth and frame sizes, however, the
constant can be relatively large due to machine effects such as
poisoning the branch predictor, invalidating the CPU's instruction
cache~\cite{EmrichH25}.

\paragraph{C Linear Stack}
\label{sec:appendix-shadow-stacks}

C pointers to stack items cannot readily be mapped to a Wasm
primitive, because Wasm prohibits taking the address of an element on
the stack. Thus, clang implements such pointers by way of maintaining
parts of the C execution stack in the linear memory. This stack is
known as the C linear stack.

To maintain the validity of the linear stack it too must be
administratively swapped when a Wasm stack switch occurs. In the
Asyncify backend, we get this administrative work for free, since it
uses only a single Wasm execution. However, it prohibits passing
stack-item pointers across context switches, because the addresses of
the pointees are not stable, since they may have been moved
temporarily to an Asyncify heap structure. Programs using that feature
become ill-behaved.

In the WasmFX backend, we maintain a C linear stack per continuation,
thus we switch the C linear stack and continuation stack in
tandem. The C linear stacks remain stable, meaning it is actually
possible to pass stack pointers across contexts with the WasmFX
backend. An alternative implementation of the C linear stack handling
would be to copy a prefix of it to a designated heap areas on each
stack switch. In our experiments the difference in performance is
negligible, thus we opted for the simpler implementation.

\section{Producer Implementation: OCaml}
\label{sec:appendix-implementation-ocaml}

OCaml 5 provides \emph{effect handlers} as its primitive mechanism for
non-local control flow~\citep{Sivaramakrishnan21}.  Generators,
green-threads, and asynchronous I/O are all programmed as libraries on
top of them. Four operations matter for compilation:
\begin{itemize}
  \item \emph{Running} a computation under a handler
    (\verb|Effect.Deep.match_with|), which installs a value handler,
    an exception handler and an effect handler.
  \item \emph{Performing} an effect (\verb|Effect.perform|), which
    suspends the current computation and passes the effect, together
    with a continuation representing the rest of the computation, to
    the nearest enclosing handler.
  \item \emph{Resuming} a continuation, either with a value
    (\verb|continue|) or with an exception (\verb|discontinue|).
    Continuations are one-shot: resuming a continuation a second time
    raises an exception.
  \item \emph{Reperforming} an effect: a handler that does not handle
    an effect forwards it to the next enclosing handler.
\end{itemize}
The native OCaml runtime runs each computation under a handler on its
own \emph{fiber}, a small heap-allocated stack. Unlike the fibers of
Sec.~\ref{sec:fiber-c}, OCaml fibers are not independent threads:
they nest like the handlers that delimit them, each fiber's parent
being the fiber on which its handler was installed. An OCaml fiber is
thus close to a WasmFX stack segment (Sec.~\ref{sec:design}), whose
handler is installed by \verb|resume|. Performing an
OCaml effect and resuming a continuation are then WasmFX stack switches.

The \verb|wasm_of_ocaml| compiler has three backends, 1)~using a CPS translation and no stack switching, 2)~targeting JavaScript Promise Integration (JSPI) which is a special Wasm engine feature similar (in some ways) to stack switching, and 3)~targeting WasmFX itself. Characteristics of the backends are tabulated in Table~\ref{tab:appendix-ocaml-backends}.

\begin{table}
\begin{tabular}{lccc}
  & CPS & JSPI & WasmFX \\
  \hline
  Program transformation & partial CPS & none & none \\
  Suspension mechanism & explicit fibers & Promises & \verb|suspend|/\verb|resume| \\
  JavaScript round-trip per switch & no & yes & no \\
  Code size & larger & unchanged & unchanged \\
  Resume after $n$ reperforms & $O(1)$ & $O(1)$ & $O(n)$ \\
  Handlers inside JavaScript callbacks & yes & no & yes \\
  \hline
\end{tabular}
\caption{The three implementations of OCaml effect handlers in
  \texttt{wasm\_of\_ocaml}. ``Unchanged'' code size means the same as
  when effect handlers are disabled.
  \label{tab:appendix-ocaml-backends}}
\end{table}

\subsection{Existing compilation: CPS}
\label{sec:appendix-ocaml-cps}

The CPS implementation rewrites into continuation-passing style every
function that may be involved in effect handling: such a function
takes an extra argument, its continuation, which is a closure that it
calls with its result instead of returning. A static analysis detects
the parts of the program that cannot involve effects and keeps them in
direct style. The analysis works well on monomorphic code, but much
less so on code that makes heavy use of higher-order functions, such
as programs written in monadic style with promise-based concurrency
libraries.

Once the program is in CPS, the stack is explicit: the rest of a
computation is an ordinary heap-allocated closure. The runtime keeps
the chain of nested fibers, from the innermost to the outermost,
as a linked list in the heap. Each fiber
records its value, exception and effect handlers and,
while it is not running, the
continuation at which to resume it. Performing an effect pops the
current fiber off the chain, wraps it in an OCaml continuation object,
and calls the effect handler on the parent fiber. Resuming a
continuation pushes its fibers back onto the chain and calls the saved
continuation. Each operation thus costs a few closure calls and
pointer updates, independently of the depth of the stack.

Since the chain of fibers is an explicit data structure,
reperforming an effect is also cheap: the runtime \emph{eagerly}
appends the fiber of the handler that declined the effect to the
continuation object, and calls the next handler directly. The
continuation received by the outer handler thus holds the whole list
of fibers between the point where the effect was performed and that
handler, and resuming it costs $O(1)$, whatever the number of handlers
the effect was forwarded through.

On the other hand, CPS slows down ordinary code. Instead of relying on
the Wasm stack, the code manages its continuation by hand: at what
would otherwise be a non-tail call, a closure must be allocated for
the continuation, holding the live variables that would otherwise stay
in the caller's frame, and returning a value becomes an indirect call
to that closure. So that the stack does not grow, all calls become
tail calls, using the Wasm tail-call instructions.
The transformed code is also larger: on a large program, the
\texttt{js\_of\_ocaml} compiler itself, the CPS version is about 20\%
larger than the version compiled with effect handlers disabled
(5.37\,MB vs.\ 4.48\,MB). Our experiments
(Sec.~\ref{sec:experiments}) reflect this trade-off: switching is
cheap, but code that rarely or never switches takes about 1.4 times
as long as its WasmFX version (Fig.~\ref{fig:relative-speedup}).

\subsection{Existing compilation: JS}
\label{sec:appendix-ocaml-js}

The CPS transformation was first developed for \texttt{js\_of\_ocaml}.
JavaScript offers no way to capture a stack: generators and
\verb|async| functions can only suspend a single frame, so they do
not avoid transforming every function between a handler and the point
where an effect is performed. Moreover, JavaScript engines (with the
exception of Safari's) do not implement proper tail calls, so the
JavaScript version of the CPS code tracks the call depth and, when it
exceeds a threshold, returns to a trampoline that performs the pending
call on an empty stack.

To avoid paying for CPS everywhere, \texttt{js\_of\_ocaml} also
provides a \emph{double translation} mode. Each function that may be
involved in effect handling is compiled twice, in direct style and in
CPS, and the choice between the two versions is made at run time:
only code running under an effect handler uses the CPS versions. When
CPS code calls an unknown function, it first checks whether the
function has a CPS version. If it does not, the function cannot
perform an effect, so it is called in direct style and its result is
passed to the continuation. Conversely, when direct-style code
installs a handler, the runtime runs the CPS version of the
computation to completion on a fresh fiber.

Double translation is currently being ported to
\texttt{wasm\_of\_ocaml}. There, the two versions of a function share a
single closure, whose Wasm type is a subtype of the direct-style
closure type extended with the CPS code pointers. Direct-style code is
thus compiled exactly as when effect handlers are disabled, and
checking for a CPS version is a single cast. On the
\texttt{js\_of\_ocaml} compiler, the resulting code is within 1\% of
the size of the code compiled without effect handlers (4.52\,MB). We
do not use this mode in our experiments.

\subsection{Existing compilation: JSPI}
\label{sec:appendix-ocaml-jspi}

The JavaScript Promise Integration (JSPI) API lets Wasm code call a
JavaScript function that returns a Promise and suspend until that
Promise is resolved. A JavaScript function wrapped with
\verb|WebAssembly.Suspending| and imported into a Wasm module suspends
the calling Wasm stack, up to the innermost Wasm export wrapped with
\verb|WebAssembly.promising|, which then returns a Promise to its
JavaScript caller.

The JSPI implementation is currently the default in
\texttt{wasm\_of\_ocaml}.
Each fiber is started through a \verb|promising| export, so that it
runs on its own stack. Switching away from a fiber suspends it on a
Promise, whose resolve function serves as the continuation; resuming
the fiber resolves the Promise. As with CPS, the runtime maintains the
chain of fibers explicitly, and only relies on JSPI to save and
restore stacks.

This approach requires no program transformation, so code size is the
same as without effect handlers. However, each switch goes through
JavaScript and through the engine's Promise machinery. There is also
an expressiveness limitation: JSPI can only suspend Wasm code running
on a stack started by a \verb|promising| export. Code called back from
JavaScript does not satisfy this condition, so an OCaml callback
invoked by JavaScript cannot use effect handlers at all.

\subsection{Suspend/resume implementation}
\label{sec:appendix-ocaml-wasmfx}

\begin{figure}
\small
\begin{verbatim}
(tag $effect (param (ref eq)) (result (ref eq) (ref eq)))
(type $cont (cont (func (param (ref eq) (ref eq)) (result (ref eq)))))
(type $fiber (struct (field $value (ref eq)) (field $exn (ref eq))
                     (field $effect (ref eq)) (field $k (mut (ref $cont)))))

(func $alloc_stack (param $value (ref eq)) (param $exn (ref eq))
                   (param $effect (ref eq)) (result (ref eq))
  (struct.new $fiber (local.get $value) (local.get $exn) (local.get $effect)
    (cont.new $cont (ref.func $apply))))      ;; $apply f v computes f v

(func $perform (param $eff (ref eq)) (result (ref eq))
  (if (i32.eqz (global.get $effect_allowed))
    (then (return_call $raise_unhandled (local.get $eff))))
  (suspend $effect (local.get $eff))          ;; resumed with a pair f, v
  (return_call $apply))                       ;; compute f v

(func $resume (param $fiber (ref $fiber)) (param $f (ref eq)) (param $v (ref eq))
              (result (ref eq))
  ...                                         ;; set $effect_allowed to 1
  (block $on_exn (result (ref eq))
    (block $on_effect (result (ref eq) (ref $cont))
      (local.set $res
        (try (result (ref eq))
          (do (resume $cont (on $effect $on_effect)
                (local.get $f) (local.get $v)
                (struct.get $fiber $k (local.get $fiber))))
          (catch $ocaml_exception (br $on_exn))))
      ...                                     ;; restore $effect_allowed
      (return_call $apply (struct.get $fiber $value (local.get $fiber))
        (local.get $res)))
    (local.set $k) (local.set $eff)
    ...                                       ;; restore $effect_allowed
    (struct.set $fiber $k (local.get $fiber) (local.get $k))
    (return_call $apply2 (struct.get $fiber $effect (local.get $fiber))
      (local.get $eff) (call $make_continuation_object (local.get $fiber))))
  (local.set $exn)
  ...                                         ;; restore $effect_allowed
  (return_call $apply (struct.get $fiber $exn (local.get $fiber))
    (local.get $exn)))
\end{verbatim}
\caption{Simplified core of the WasmFX implementation of OCaml effect
  handlers. The handling of JavaScript exceptions and the one-shot
  check are elided.
  \label{fig:appendix-ocaml-wasmfx-runtime}}
\end{figure}

The WasmFX implementation leaves the compilation of user code
untouched: the CPS transformation is skipped, and the effect
primitives are compiled into plain calls to runtime functions. Apart
from enabling the stack-switching feature in Binaryen, which
\texttt{wasm\_of\_ocaml} uses to optimise its output, the only change
is a runtime module, of which Fig.~\ref{fig:appendix-ocaml-wasmfx-runtime}
shows the core. User code is compiled as if effect handlers did not
exist, and the code size is the same as with effect handlers disabled.

\paragraph{Fibers}
A fiber is a record holding the value, exception and effect handlers,
and a reference to the current Wasm continuation of the computation.
Unlike in the two other implementations, there are no links between
fibers: their nesting is entirely captured by the engine-managed
continuations. Allocating a fiber creates a fresh continuation with
\verb|cont.new|. Its function, \verb|$apply|, applies a closure to
an argument; when the fiber is first resumed, it is passed the
computation and its argument.

\paragraph{Resuming}
\verb|$resume| switches to the continuation stored in the fiber, with
an \verb|on| clause for the single tag \verb|$effect|, and handles the
three ways the fiber can give control back. If the computation
returns, the value handler is called with its result. If it raises an
exception, the exception handler is called. If it performs an effect,
control reaches the \verb|$on_effect| block with the effect and a new
Wasm continuation, which is stored in the fiber; the fiber is then
wrapped in an OCaml continuation object, and the effect handler is
called. In all three cases, the handler is called in tail position, so
handler dispatch does not grow the stack, and the handler runs on the
parent stack, that of the caller of \verb|$resume|.

\paragraph{Performing}
\verb|$perform| is a single \verb|suspend| instruction. When the fiber
is later resumed, \verb|suspend| returns a pair of a closure and a
value, and \verb|$perform| applies the closure to the value. Both
ways to resume a continuation are thus handled uniformly:
\verb|continue k v| passes an identity closure, so that \verb|perform|
returns \verb|v|, while \verb|discontinue k exn| passes a closure that
raises \verb|exn|, so that the exception is raised by ordinary code
running on the fiber.

The more direct mapping would be to resume with \verb|v| alone and to
implement \verb|discontinue| with \verb|resume_throw|, creating the
initial continuation with \verb|cont.bind|. We experimented with this
variant using OxCaml, an extended version of the OCaml compiler whose
different implementation of effects, with dedicated \texttt{continue}
and \texttt{discontinue} primitives, makes both mappings natural. It
brought no benefit: the cost of calling a closure is negligible
compared to a \verb|resume|/\verb|suspend| round trip, and the
closures are preallocated, so resuming does not allocate.
Discontinuing is dominated by the cost of raising an exception in V8,
whichever way the exception is raised. Forwarding an exception through
a reperformed effect is slower with \verb|resume_throw|, as the
exception then has to be thrown twice: once into the \verb|suspend| of
the reperforming frame, and again into the inner fiber. Finally, fiber
creation is slightly slower, due to \verb|cont.bind|.

\paragraph{One-shot continuations}
OCaml continuations are one-shot, as Wasm continuations are. The OCaml
continuation object holds a reference to the fiber, which is cleared
when the continuation is used; using it a second time then raises an
exception. WasmFX continuations behave the same way: a continuation is
consumed by \verb|resume| and can never be resumed twice.

\paragraph{Forwarding effects}
Since effect handlers run on the parent stack, reperforming an effect
is also a single \verb|suspend| instruction: it suspends the parent
stack, and the engine delivers the effect to the next enclosing
handler. The suspended \verb|%reperform| frame becomes part of the new
continuation. When this continuation is resumed, \verb|suspend|
returns in \verb|%reperform|, which then resumes the inner fiber, with
a tail call so that the Wasm stack does not grow.
Thus \verb|%perform| and \verb|%reperform| differ only in what they
do once resumed, whereas the CPS and JSPI implementations need distinct
code that manipulates the chain of fibers.

OCaml programs typically use many different effects, but they are all
performed with the single tag \verb|$effect|. This is forced by the
semantics of OCaml effect handlers. An effect is a value of the
extensible type \verb|'a Effect.t|, whose constructors can be created
at run time, whereas Wasm tags are static. And a handler does not
declare which effects it handles: its effect clause is an ordinary
function that inspects the effect and either handles it or declines,
in which case the \verb|Effect| module of the standard library forwards
the effect to the enclosing handler with \verb|%reperform|. Selecting
the handler is thus a linear search through the enclosing handlers in
all three implementations, as in the native runtime.

The downside is that the WasmFX implementation defers the work that
the other implementations perform eagerly. After an effect has been
forwarded through $n$ handlers, resuming the continuation goes back
down through the $n$ suspended \verb|%reperform| frames, one
\verb|resume| at a time, before reaching the original fiber:
resumption costs $O(n)$ instead of $O(1)$. We could recover
constant-time resumption with the \verb|switch| instruction
(Sec.~\ref{sec:switch}). Instead of relying on the nesting of stacks
provided by \verb|resume| and \verb|suspend|, the runtime would then
maintain the chain of fibers itself, as the CPS and JSPI
implementations do, and switch directly from one fiber to another.
Reperforming an effect would extend the continuation, and resuming it
would switch straight to the fiber where the effect was performed. We
chose not to: this would reintroduce the bookkeeping that the WasmFX
implementation avoids, and slow down the common case, where effects
are performed and resumed without being forwarded, in order to speed
up the rare case of long chains of reperforms.

\paragraph{Unhandled effects and JavaScript frames}
In WasmFX, a \verb|suspend| instruction with no enclosing handler for
its tag traps, and a trap cannot be caught. In OCaml, on the other
hand, an unhandled effect raises the exception
\verb|Effect.Unhandled|. In the native OCaml runtime, an effect
cannot be performed across a C frame either: an effect performed in a
callback from C cannot reach a handler installed outside the callback,
and also raises \verb|Effect.Unhandled|. JavaScript frames play the
same role here, and WasmFX forbids suspending across them.

The runtime must therefore know, \emph{before} suspending, whether a
handler can receive the effect. It maintains a global flag,
\verb|$effect_allowed|, which is set when the current code runs
under a \verb|$resume| frame with no JavaScript frame in between.
\verb|$resume| sets the flag while the fiber runs and
restores its previous value on each exit. The JavaScript wrappers of
OCaml callbacks clear it for the duration of the callback, as does
\verb|Effect.assume_no_perform|. When the flag is clear,
\verb|%perform| raises \verb|Effect.Unhandled| instead of suspending,
and \verb|%reperform| resumes the inner fiber with a closure raising
\verb|Effect.Unhandled|, so that the exception is raised where the
effect was originally performed, as in the native OCaml runtime. A
handler installed inside a JavaScript callback works normally.

An earlier version of the runtime instead ran the whole program inside
a continuation whose handler turned escaping effects into
\verb|Effect.Unhandled|. This did not cover JavaScript callbacks, and,
since the whole program then ran on a secondary stack, every call from
OCaml into JavaScript caused the Wasm engine to switch stacks.

\paragraph{Instruction subset}
The implementation uses a single tag and only three instructions:
\verb|cont.new|, \verb|resume| and \verb|suspend|. OCaml effect
handlers are asymmetric: a computation returns, raises an exception,
or performs an effect, and control always goes back to the nearest
handler, so a single tag suffices. OCaml exposes neither symmetric
transfers between stacks nor partially applied continuations, so there
is no use for \verb|switch| or \verb|cont.bind|. Finally, as
discussed above, \verb|discontinue| does not need
\verb|resume_throw|.

\section{Producer Implementation: Kotlin}
\label{sec:implementation-kotlin-appendix}

Kotlin supports coroutines~\citep{ElizarovBAU21} at the language level through
\emph{suspend functions}: functions marked with the \verb|suspend|
modifier, which may be called only from other suspend functions.
Every call to a suspend function is a potential suspension point.

To bridge the gap between the synchronous and asynchronous worlds
there are coroutine builders: typically non-suspending functions taking a suspending lambda as a parameter.
Builders are responsible for properly creating and starting a coroutine.

The standard library provides only a few coroutine builders, such as
the generator builders \verb|sequence| and \verb|iterator|, and no builders for concurrency.
Instead, it offers a minimal low-level API for library authors.

\begin{figure}
\begin{lstlisting}[style=kotlin]
interface Continuation<in T> {
    public val context: CoroutineContext
    public fun resumeWith(result: Result<T>)
}
\end{lstlisting}
\caption{Kotlin Continuation interface \label{fig:kotlin-continuation-interface}}
\end{figure}

The \verb|Continuation<T>| interface (Fig.~\ref{fig:kotlin-continuation-interface})
is the only representation of a coroutine in the API.
It stands for the rest of a coroutine's computation, waiting for a value of type \verb|T|,
and may refer either to a coroutine that has not started yet or to a suspended one.
By calling \verb|Continuation<T>.resumeWith| a coroutine could be resumed with a provided result.
If the provided value is a failure, the coroutine will continue execution as if the exception it holds thrown at the suspension point.
The property \verb|context| gives access to a storage associated with the coroutine, it is is somewhat analogous to thread-local storage.

\begin{figure}
\begin{lstlisting}[style=kotlin]
fun <T> (suspend () -> T).createCoroutineUnintercepted(
    completion: Continuation<T>
): Continuation<Unit>

fun <T> suspendCoroutineUninterceptedOrReturn(
    crossinline block: (Continuation<T>) -> Any?
): T
\end{lstlisting}
\caption{Kotlin low-level coroutine API \label{fig:kotlin-coroutine-api}}
\end{figure}

The extension function \verb|createCoroutineUnintercepted| (Fig.~\ref{fig:kotlin-coroutine-api})
creates a coroutine corresponding to provided extension receiver, a suspending lambda.

The coroutine is created in suspended state and returned as a \verb|Continuation<Unit>|.
Resuming the continuation starts the coroutine, which runs the provided lambda until the first suspension.
When the the lambda eventually finishes, normally or with an exception, the coroutine passes a result to the
\verb|completion| continuation by calling \verb|resumeWith| on it.

\begin{sloppypar}
The suspending function \verb|suspendCoroutineUninterceptedOrReturn| provides access to the
current continuation and allows suspending the current coroutine via the provided lambda.
The instance of \verb|Continuation| passed to the lambda as an argument represents the rest of the coroutine
after this call.
If the lambda returns an ordinary value, it is used as the result of \verb|suspendCoroutineUninterceptedOrReturn|
and the coroutine continues execution without suspending.
If the lambda returns the special \verb|COROUTINE_SUSPENDED| marker value, the coroutine suspends execution
and returns control to the code that started or last resumed it.
The only way to resume the coroutine later is using the provided continuation, which is typically stored somewhere, e.g.\
in a callback or a queue.
Calling \verb|resumeWith| on the continuation resumes the coroutine from the \verb|suspendCoroutineUninterceptedOrReturn| call,
by returning the provided value or throwing the provided exception.
\end{sloppypar}

\andreas{I'm afraid I don't understand the description of this second function. Is the coroutine it talks about the current continuation? But what does it mean to suspend the current continuation? What is executed instead?}
\zalim{Rewrote it, please check.
The continuation here refers to an instance of kotlin.coroutines.Continuation.
A (Kotlin) coroutine is a suspendable computation, when it is suspended, control returns to a place where it was started or last resumed.
The (Kotlin) Continuation instance is the way to resume (or start) the computation.}

These two functions, together with \verb|Continuation.resumeWith|, form the core part of the coroutine implementation in Kotlin,
allowing creating a coroutine, suspending it, and resuming it.
The rest of the coroutine machinery in the standard library and in \texttt{kotlinx.coroutines} is built on top of them.

For simplicity some details that do not matter for the implementation,
such as the coroutine context, interception of continuations by dispatchers and cancellation,
are omitted. They are described by \citet{ElizarovBAU21} and in the
Kotlin coroutines design document~\citep{KotlinCoroutinesKEEP}.

\paragraph{Baseline: CPS + state machine}
\label{sec:kotlin-baseline-appendix}

To make functions suspendable and resumable the Kotlin compiler
applies the same transformation to all suspend functions:
a continuation-passing-style translation combined with a state machine.
Each suspend function receives an additional parameter (\emph{completion}),
the continuation of its caller, and its return type becomes
\verb|Any?| so that the function may return either a value of its original type or
the special marker \verb|COROUTINE_SUSPENDED|.

A suspend function that contains suspension points in non-tail position is compiled into a state machine.
The compiler generates a continuation class extending the internal class \verb|CoroutineImpl|
whose fields hold the current state of the state machine,
the local variables that are live across suspension points,
and a value or exception received on resumption.
The body of the original function becomes a \verb|doResume| method,
split at every suspension point into states selected by a jump table inside a loop.
On every call the function allocates a fresh instance of the associated continuation class,
regardless of whether it eventually suspends.
Before each call to another suspend function the state field is set to the next state.
After the call, the returned value is checked: if it is \verb|COROUTINE_SUSPENDED|,
the function immediately returns the marker,
so a suspension unwinds the entire call stack down to the point where
the coroutine was started or resumed.
Otherwise the state machine continues execution by switching to the next state.

A function whose only suspend call is in tail position is compiled as an ordinary
function that forwards its completion, and a suspend function
without suspend calls is an ordinary function.

Resumption does not rebuild the stack: \verb|CoroutineImpl.resumeWith| calls \verb|doResume| of the innermost
continuation, which jumps to the saved state.
When it completes with a result rather than the marker,
the value is passed to the continuation of its caller,
and so on along the chain of continuation objects in a loop rather than by recursion.

This scheme doesn't require any special support from a runtime, but it has costs that are paid by
all suspend functions, whether or not they actually suspend:
an allocation per suspend-function call, field accesses instead of local accesses for variables,
a check and a cast of every suspend call's result, boxing of primitive results,
and an increase in code size due to the state machines and continuation classes.

\paragraph{Suspend/resume implementation}

Kotlin's coroutine model maps closely onto WasmFX primitives: a suspended Kotlin coroutine,
like a Wasm continuation, captures the rest of a computation and can be resumed exactly once.
As a result, the compiler eliminates the overheads listed above: per-call allocations,
storing locals into fields and checks for the suspension marker. Preserving original types
of suspend functions, it avoids casts and boxing.

Coroutine instance is created only at the boundary between blocking and
suspending code, i.e.\ when the non-suspend code instantiates a coroutine via
\verb|createCoroutineUnintercepted| (directly, or through builders such as
\verb|launch| or \verb|async| builders of \texttt{kotlinx.coroutines}).
Only then is \verb|cont.new| used to allocate a new Wasm stack, on which
the suspend lambda starts running when the coroutine is first resumed.
Within the coroutine, a call from one suspend function to another is a regular
Wasm \verb|call| on the coroutine's Wasm stack.

\begin{sloppypar}
Starting or resuming the coroutine (\verb|CoroutineImplStackSwitching.resumeWith|) executes \verb|resume| on it,
installing a handler for a single control tag.
\verb|suspendCoroutineUninterceptedOrReturn(f)| performs a conditional suspension of
the running coroutine. It immediately executes the function parameter \verb|f|,
providing it the \emph{current continuation}: a Kotlin \verb|Continuation|
representing the remainder of the coroutine from the return of this call.
Three cases are possible:
\begin{itemize}
  \item \emph{Immediate result.} \verb|f| returns a regular value, which
  becomes the result of the call.
  \item \emph{Asynchronous resumption.} \verb|f| returns \verb|COROUTINE_SUSPENDED|, and the continuation is
  resumed later; by calling \verb|suspend| instruction, it jumps to the installed handler
  at the preceding call of \verb|CoroutineImplStackSwitching.resumeWith|.
  \item \emph{Synchronous resumption.} \verb|f| calls \verb|resumeWith| on
  the continuation \emph{before} returning \verb|COROUTINE_SUSPENDED|.
\end{itemize}
\end{sloppypar}
All three cases are unproblematic in the CPS translation, where the
continuation is an ordinary object that can be invoked at any time.

\begin{sloppypar}
At the Wasm level, however, \verb|f| must receive the continuation before
it is known whether the coroutine will suspend. A na\"ive implementation
therefore executes \verb|suspend| first and runs \verb|f| in the handler,
on the parent stack. This handles all three cases, but the coroutine
pays for a full \verb|suspend|/\verb|resume| round trip even when
\verb|f| may immediately invoke the continuation or return a value
and no \verb|suspend| instruction call is necessary.
\end{sloppypar}

\begin{sloppypar}
To allow \verb|f| to invoke the continuation immediately without an
extra \verb|suspend|/\verb|resume| cycle at the Wasm level, \verb|suspendCoroutineUninterceptedOrReturn|
defers \verb|suspend| until \verb|f| actually returns \verb|COROUTINE_SUSPENDED|.
\verb|f| runs directly on the coroutine's stack, and the coroutine object holds no Wasm
continuation while the coroutine is running. When an actual
suspension happens, the Wasm continuation is captured by the handler and
stored in the coroutine object, to be resumed later.

In the \emph{Synchronous resumption}, there is no suspended continuation to
resume. Instead, \verb|resumeWith| records the result in the \verb|CoroutineImplStackSwitching|;
when \verb|f| then returns \verb|COROUTINE_SUSPENDED|,
\verb|suspendCoroutineUninterceptedOrReturn| completes with the saved value
without suspending.
\end{sloppypar}

Kotlin coroutines are asymmetric: a suspended coroutine always gives
control back to whoever resumed it. A single tag therefore suffices, and \verb|switch|
(Sec.~\ref{sec:switch}) is of no use: scheduling decisions are made by
dispatchers in the code that runs between coroutines, so control
never transfers directly from one coroutine to another.

\section{Producer Implementation: Go}
\label{sec:appendix-implementation-go}

We implemented a preliminary prototype WasmFX backend for Go (based on
Go 1.27).
Go supports a native concurrency mechanism called \emph{goroutines},
and a message-passing system through \emph{channels}. The prototype
calls suspend/resume from the goroutine switching runtime.

\paragraph{Baseline: State machine}
\label{sec:appendix-go-impl}

The baseline implementation uses an outermost stack frame,
\verb|wasm_pc_f_loop|, which repeatedly invokes the ``current
function'' in a loop. Any code that wishes to trigger a goroutine
switch will place the new target stack in a global variable and then
return frame-by-frame to the loop, which invokes the new stack's
current routine, identified as a PC value. To support suspending in
the middle of any function, the PC values include both a function
identifier (\verb|PC_F|) and a block identifier within the function
(\verb|PC_B|). Each function starts with a jump table so that
execution can always jump into the chosen block. This jump table is
also used for intra-function control flow: conditions and loops will
routinely set a block identifier and jump back to the jump table.

The baseline passes all function arguments through the linear memory,
which supports both the \verb|wasm_pc_f_loop| and the
garbage-collector; the GC relies on crawling all existing stacks for
data that is ``live''. It uses knowledge of which function owns each
frame to determine which locals may represent pointers. Furthermore,
Go allows pointers to local variables; such data is placed in Wasm's
linear memory by the Go compiler, as Wasm has no facility for pointers
into Wasm stack data.

The machinery developed for stack switching in the baseline would
ideally be eliminated in a suspend/resume implementation.

However, most of the pieces are \emph{also} required by some other
aspect of the implementation. The linear-memory stack pointer is
required to support pointers to stack data and the garbage-collection
algorithm. The function-identifying part of the linear-memory return
address also needed by the garbage collector.

The jump table can theoretically be removed once suspend/resume are
used for non-local control flow, but the compiler has made the
transformation to a jump-table format early in its pipeline, making it
an engineering challenge to recreate natural control flow. Early
experiments with such a technique show promising speed gains, but
these are not ready for publication.

\paragraph{Suspend/resume implementation}
The implementation of the WasmFX backend using suspend and resume
instructions was largely routine, but did involve some surprises.

Crucially, the outermost frame that calls a function based on the
current stack's topmost PC value can be straightforwardly replaced
with a function that instead uses \verb|resume| to resume the current
goroutine's stored \emph{continuation}.

However, the suspension of goroutines is more involved.
Whereas the suspend instruction both \emph{captures the current
continuation} and jumps to some generic handler, the Go runtime is
designed so that user code captures its state and switches to a system
stack, where a nontrivial scheduler selects the next goroutine.
Then the runtime expects to perform a non-local jump to the outer loop
\emph{which does not return} to the scheduler code.
Essentially, the high-level scheduler code does a stack-capturing step
but then runs for some time, building up a temporary stack, before
abandoning it and jumping out to the outer loop.

This scheduler design therefore demonstrates a scenario in which
symmetric stack-switching (as proposed in the \verb|switch|
instruction, Sec.~\ref{sec:switch}) does not provide an advantage.
The \verb|switch| instruction allows switching directly from an
outgoing thread to an incoming thread (albeit, typically via a
scheduling subroutine). For Go, that would be inappropriate as the
intermediate context, the scheduler, \emph{must not} be preserved for
a subsequent switch.

\section{Appendix: CLI options used in experiments}
\label{app:configuration}

\subsection{C Engine Flags}
\label{app:c-flags}

The following flags were used to configure the WebAssembly engines for the C experiments:

\begin{description}
  \item[Wasmtime:]
  \texttt{--allow-precompiled -W=stack-switching}

  \item[V8:]
  \texttt{--experimental-wasm-wasmfx}

  \item[Wizard:]
  \texttt{--ext:stack-switching --ext:gc --stack-size=65536}

  \texttt{--mode=dyn --inline-max-depth=3}
\end{description}

\subsection{Binaryen Flags}
\label{app:binaryen-flags}

The following flags were used for WebAssembly binary processing
for the C experiments:

\begin{description}
    \item[Binaryen:]
    \texttt{--enable-nontrapping-float-to-int
    --enable-exception-handling}

    \texttt{--enable-reference-types
    --enable-multivalue
    --enable-bulk-memory
    --enable-gc
    --enable-stack-switching}

    \item[wasm-opt:]
    \texttt{-O3 --closed-world -Oz}

    \item[Asyncify:]
    \texttt{--asyncify}
\end{description}

\subsection{WASI Compilation Flags}
\label{app:wasi-flags}

The C programs targeting WASI were compiled with the following flags:

\begin{verbatim}
-std=c17 -Wall -Wextra -Werror -Wpedantic
-Wno-strict-prototypes -O3 -I inc
\end{verbatim}

\subsection{OCaml Configuration}
\label{app:ocaml-config}

The OCaml programs were built using the following Dune configuration:

\begin{verbatim}
(executables
 (names itersum treesum pi)
 (libraries unix)
 (modules itersum treesum pi)
 (modes wasm)
 (wasm_of_ocaml
  (compilation_mode whole_program)
  (flags
   (:standard <FLAGS>))))
\end{verbatim}

where \verb|<FLAGS>| is either
\verb|--effects=cps | or \verb|--effects=native |

\subsection{Kotlin Configuration}
\label{app:kotlin-config}

The Kotlin project used the following Gradle version catalogue:

\begin{verbatim}
[versions]
kotlin = "2.4.20"
kotlinxCoroutines = "1.10.2"
undercouch = "5.6.0"
wasmtime = "v43.0.0"
binaryen = "130"

[libraries]
kotlinx-coroutines-core = {
    module = "org.jetbrains.kotlinx:kotlinx-coroutines-core",
    version.ref = "kotlinxCoroutines"
}

[plugins]
kotlinMultiplatform = {
    id = "org.jetbrains.kotlin.multiplatform",
    version.ref = "kotlin"
}
undercouchDownload = {
    id = "de.undercouch.download",
    version.ref = "undercouch"
}
\end{verbatim}
The gradle file sets the flag \verb|-Xwasm-use-stack-switching-proposal| when compiling for WasmFX.

\end{document}